\documentclass[aps,prd,twocolumn,superscriptaddress,nofootinbib,floatfix]{revtex4-2}
\usepackage{graphicx}
\usepackage{amsmath,amssymb}
\usepackage{url}

\newcommand{\Msun}{M_\odot}
\newcommand{\MeVfm}{MeV\,fm$^{-3}$}
\newcommand{\mutr}{\mu_B^{\rm tr}}
\newcommand{\snb}{s/n_B}
\newcommand{\Yl}{Y_l}
\newcommand{\munu}{\mu_{\nu_e}}

\begin{document}

\title{Hyperons, trapped neutrinos and the fate of quark cores in isentropic proto-neutron stars}

\author{J. P. Carlomagno}
\email{carlomagno@fisica.unlp.edu.ar}
\affiliation{IFLP, CONICET -- Departamento de F\'{\i}sica, Facultad de Ciencias Exactas, Universidad Nacional de La Plata, C.C. 67, 1900 La Plata, Argentina}

\author{G. A. Contrera}
\email{contrera@fisica.unlp.edu.ar}
\affiliation{IFLP, CONICET -- Departamento de F\'{\i}sica, Facultad de Ciencias Exactas, Universidad Nacional de La Plata, C.C. 67, 1900 La Plata, Argentina}

\author{A. G. Grunfeld}
\email{agrunfeld@iafe.uba.ar}
\affiliation{CONICET, Godoy Cruz 2290, Buenos Aires, Argentina}
\affiliation{Instituto de Astronom\'{\i}a y F\'{\i}sica del Espacio (IAFE, CONICET-UBA), Ciudad Universitaria, 1428, Buenos Aires, Argentina}

\begin{abstract}
We study hot isentropic hybrid stars with a color-superconducting quark core and a hyperonic hadronic mantle. Quark matter is described by a nonlocal chiral quark model with scalar, vector and diquark interactions, and hadronic matter by a density dependent relativistic mean-field (DDRMF) model with the DD2 parametrization extended with hyperons and the $\phi$ meson. A scan of the quark couplings and of a bag pressure in cold matter shows that the size of the quark core is controlled by the transition chemical potential, while the maximum mass is set by the quark couplings. We then select two sets with the same quark phase and $M_{\max}\simeq 2.06\,\Msun$ that deconfine before (set A) and after (set B) the hyperon onset. Both sets are studied at entropies per baryon $\snb=1-5$, with trapped neutrinos ($\Yl=0.4$) and in neutrino-free matter, joining the hadronic and quark isentropes through a mixed phase whose ends have different temperatures: matter heats up as it deconfines at low entropy and cools down at high entropy. At finite entropy the two sets become similar: trapped neutrinos lower the transition density at low entropy and suppress the hyperons, whereas temperature populates them, so that at $\snb\gtrsim 3$ both sets have about 10\% or more hyperons at the transition. In neutrino-free matter at low entropy, hyperons delay the deconfinement of set B to the end of the stellar sequence. The onset mass of deconfinement grows with entropy, while the maximum mass of the compact hybrid branch remains at 2.0--2.2\,$\Msun$ for both lepton conditions, and twin-like configurations appear for set A at high entropy in neutrino-free matter; with a purely nucleonic hadronic phase they also appear with trapped neutrinos and for set B. Following a proto-neutron star at fixed baryonic mass, we find that the quark core present at birth is erased during deleptonization: for set A it reappears when the star cools down, whereas for set B the hyperons prevent it from reappearing over a range of masses. Neither set shows a delayed collapse to a black hole.
\end{abstract}

\maketitle

\section{Introduction}
\label{sec:intro}

Dense matter at temperatures of tens of MeV, possibly with trapped neutrinos, is produced in core-collapse supernovae, in proto-neutron stars and in the remnants of binary neutron-star mergers~\cite{r1}. Its composition and phase structure can differ substantially from those of cold neutron stars, and a first-order transition to deconfined quark matter under these conditions could leave signatures in the dynamics of such events~\cite{r2}.

In previous works~\cite{r3,r4} we studied hot hybrid stars within a nonlocal chiral quark model at finite temperature, along isotherms with trapped neutrinos~\cite{r3} and along isentropes in neutrino-free matter~\cite{r4}, and found thermal twin-like configurations. Here we extend that work: the hadronic phase contains hyperons; we consider matter with trapped neutrinos at fixed lepton fraction, instead of the ansatz $\munu=2T$ of Ref.~\cite{r3}, as well as neutrino-free matter; and the vector interaction of the quark sector is nonlocal, while it was local in Refs.~\cite{r3,r4,r5}.

Hyperons are expected to appear at about two to three times the nuclear saturation density, and the softening they produce makes it difficult to reach the observed $2\,\Msun$ stars, the so-called hyperon puzzle~\cite{r6}. A standard approach is an additional repulsion among hyperons mediated by the hidden-strangeness vector meson $\phi$~\cite{r1,r7}. We include it in the  DD2 parametrization considering the meson-hyperon coupling constants in the SU(6) flavor symmetry, which is enough for the hyperonic hadronic EOS to support $2\,\Msun$ stars. In a hybrid EOS, hyperons affect the composition of matter only if their onset occurs before the deconfinement transition. The relative ordering of these two thresholds depends on the parameters of the quark model. Rather than fixing these parameters a priori, we scan the diquark and vector couplings, as well as the bag pressure, in cold matter, and use the scan to choose the parameter sets for the finite-temperature study.

A proto-neutron star is born hot and lepton rich. During the first seconds after core bounce the neutrinos are trapped in its interior, the lepton fraction stays close to its value at collapse, $\Yl\simeq 0.3$--0.4, and the entropy per baryon is of order one. As the neutrinos diffuse out, the core deleptonizes and heats up to $\snb\simeq 2$, and only after about a minute does the star become a cold, catalyzed neutron star~\cite{r8,r9}. The remnants of binary neutron-star mergers reach similar or higher temperatures, of several tens of MeV, with a lower lepton content~\cite{r1,r2}. Under these conditions the EOS is not fixed by its cold limit: the composition depends on the entropy and on the lepton fraction, and so do the location and the strength of a phase transition. Trapped neutrinos fix the lepton fraction, which makes the matter more isospin symmetric and modifies both the composition and the location of the phase transition~\cite{r8,r10,r11,r12}. In nucleon--quark models the high lepton content usually delays deconfinement, so that quark matter can appear during deleptonization and trigger a delayed collapse to a black hole~\cite{r8,r10,r13}. A similar delay was recently found for three-flavor 2SC quark matter described by a local NJL model, with a nucleonic hadronic phase, along isentropes with $\snb=1$--2~\cite{r14}. Trapped neutrinos also shift the hyperon onset to higher densities and reduce the hyperon abundances, whereas temperature populates the hyperons thermally~\cite{r8,r15,r16,r17}. We consider a lepton fraction $\Yl=0.4$, typical of neutrino-trapped matter, and neutrino-free matter as the opposite limit.

A first-order transition under these conditions has been proposed to leave observable imprints. In core-collapse supernovae, deconfinement in the proto-neutron star can cause its collapse and launch a second shock, which may drive the explosion and produce a characteristic burst of antineutrinos~\cite{r18,r19,r20}. In binary mergers, it can shift the dominant frequency of the postmerger gravitational-wave signal with respect to the one expected from the inspiral~\cite{r21,r22}. Thermal effects can also give rise to new branches of stellar configurations, such as a hot third family~\cite{r23} or thermal twin stars~\cite{r3,r4}, which have no counterpart in cold matter. Many of these studies use a purely nucleonic hadronic phase, and only a few include hyperons together with deconfinement at finite temperature.

Hyperons and deconfined quarks are two competing ways of softening dense matter, and both have been included in models of hybrid stars~\cite{r24,r25,r26}. Since hyperons lower the hadronic pressure, they push the transition to quark matter to higher densities, and whether the hadronic mantle contains hyperons depends on which of the two thresholds comes first. Most of these studies consider cold, catalyzed matter. At finite temperature, general-purpose hyperonic EOSs suited for supernova and merger simulations have been built with the DD2 parametrization~\cite{r15}, which is also the basis of the nucleonic HS(DD2) table~\cite{r27,r28}, and the properties of hot hyperonic proto-neutron stars have been studied at fixed entropy and lepton fraction~\cite{r16,r17}. Here we use the same DD2 parametrization, extended with the $\phi$ meson, for the hadronic phase.

For the quark phase we use effective chiral quark models of the Nambu--Jona-Lasinio (NJL) type. At the densities of compact stars neither lattice QCD nor perturbative QCD can be applied, and these models are a standard tool to describe dynamical chiral symmetry breaking and color superconductivity in this region~\cite{r29,r30,r31}. In their nonlocal versions the quark interactions are smeared by a form factor, which acts as a natural ultraviolet regulator, avoids the cutoff ambiguities of the local model, and can be related to the momentum dependence of the quark propagator found in lattice QCD~\cite{r32,r33,r34}. Within this framework, scalar diquark interactions produce a two-flavor color-superconducting (2SC) phase at intermediate densities, and a repulsive vector interaction stiffens the quark EOS enough to support hybrid stars of $2\,\Msun$~\cite{r5,r33}. In our previous works the vector interaction was local, i.e., the form factor entered only the scalar and diquark channels. Here the same form factor enters all channels, so that the vector repulsion depends on the quark momentum and saturates at high density, with a direct effect on the speed of sound of the quark phase (Sec.~\ref{sec:cs2}).

The question we address is whether the ordering of the hyperon onset and the deconfinement transition, which can be fixed in cold matter by the choice of parameters, survives in hot, lepton-rich matter, and what this implies for the evolution of a proto-neutron star. The scan in cold matter shows that the extent of the hybrid branch is controlled by the transition chemical potential and the maximum mass by the quark couplings. This allows us to choose two sets with the same quark couplings, and hence the same quark phase and practically the same maximum mass, that differ only in the bag pressure: set A deconfines before the hyperon onset and set B after it.  For both sets we build isentropic EOSs with $\snb=1$--5, joining the hadronic and quark isentropes through a mixed phase whose two ends have different temperatures. Calculations are also performed for a purely nucleonic hadronic phase to isolate the role of hyperons.

We find that the classification established in cold matter is not preserved at finite entropy. Contrary to the delay found in nucleon--quark models and in a local NJL model with 2SC pairing~\cite{r8,r10,r14}, in our model trapped neutrinos lower the transition density in cold matter and at low entropy, also for set A, which deconfines before the hyperon onset, so that this effect originates in the quark sector; at the same time they suppress the hyperons, while thermal excitation increases them. The hyperon content at the transition is determined by the balance between the two effects, which also controls the evolution of a proto-neutron star at fixed baryonic mass: the quark core present at birth is erased during deleptonization, when the star is hottest and neutrino free, and it reappears in the cold star for set A, whereas for set B it does not reappear over a range of masses, because the hyperons push the cold transition to higher density. Since the maximum baryonic mass is lowest at birth, no delayed collapse to a black hole occurs.

The paper is organized as follows. In Sec.~\ref{sec:eos} we summarize the quark and hadronic models and the construction of the hybrid EOS. In Sec.~\ref{sec:cold} we scan the parameters of the quark model in cold matter and select sets A and B. In Sec.~\ref{sec:hot} we study both sets at finite entropy per baryon: phase diagrams and EOS (Sec.~\ref{sec:phd}), particle fractions (Sec.~\ref{sec:frac}), mass--radius relations (Sec.~\ref{sec:mr}) and the evolution of a proto-neutron star at fixed baryonic mass (Sec.~\ref{sec:pns}). Our conclusions are given in Sec.~\ref{sec:concl}.

\section{Hybrid EOS}
\label{sec:eos}

We use the two-phase framework of Ref.~\cite{r3}: hadronic matter (HM) and quark matter (QM) are described by separate models, each in $\beta$ equilibrium and locally charge neutral, and the transition between them is a first-order one. Leptons (electrons and electron neutrinos) are free relativistic Fermi gases in both phases. Muons are neglected, since their abundances are small and their effect on the global properties of the star is negligible~\cite{r8,r10,r11,r12,r35}.

At fixed temperature the two phases are matched by a Maxwell construction, i.e., by the equality of the pressure and of the Gibbs free energy per baryon, $g$, in both phases. In neutrino-free matter $g=\mu_B$, while with trapped neutrinos at fixed lepton fraction $g=\mu_B+\Yl\,\munu$. When the two pressures cross more than once, we keep the first crossing at which the quark phase becomes the stable one and discard the following ones, i.e., we assume that there is no rehadronization. Repeating the construction on a grid of temperatures gives the first-order transition line in the $(\mu_B,T)$ plane.

In the $(n_B,T)$ plane the transition line splits into two boundaries, the hadronic one, $n_B^{\rm HM}(T)$, and the quark one, $n_B^{\rm QM}(T)$, which enclose the coexistence region. The isentropic hybrid EOSs are built on top of them following Ref.~\cite{r4}. For each $\snb$, the hadronic isentrope is intersected with the hadronic boundary, at a temperature $T_{\rm HM}$, and the quark isentrope with the same $\snb$ is intersected with the quark boundary, at a temperature $T_{\rm QM}$. Each end point has the Maxwell pressure of its own temperature, $p_{\rm HM}=p_b(T_{\rm HM})$ and $p_{\rm QM}=p_b(T_{\rm QM})$, where $p_b(T)$ is the pressure along the transition line. Between both ends we define a mixed phase, in which every thermodynamic quantity $X$ ($p$, $\varepsilon$, $n_B$, $T$ and $\mu_B$) is interpolated linearly in the volume fraction of quark matter, $\chi\in[0,1]$,
\begin{equation}
X(\chi)=(1-\chi)\,X_{\rm HM}+\chi\,X_{\rm QM}.
\label{eq:mix}
\end{equation}
Since $T_{\rm QM}\neq T_{\rm HM}$ in general, the pressure is not constant across the mixed phase, and the EOS has a finite slope there instead of a Maxwell plateau. As a consequence, the two ends of the mixed phase are not in mechanical (or thermal) equilibrium with each other. The mixed phase is a simple model of an adiabatic transition, in which matter at fixed entropy per baryon heats up or cools down as it deconfines, as in studies of hot third-family stars and of the hadron--quark transition in supernovae~\cite{r4,r20,r23}. This linear interpolation is a usual prescription, which we also used in Ref.~\cite{r4}. Since both ends have the same $\snb$, it keeps the entropy per baryon constant across the mixed phase, but it does not satisfy the Euler and Gibbs--Duhem relations inside it. The temperature jump $\Delta T\equiv T_{\rm QM}-T_{\rm HM}$ is discussed in Sec.~\ref{sec:phd}. In cold matter both ends coincide in pressure and the construction reduces to the usual Maxwell construction in $\mu_B$.

\subsection{QM EOS}
\label{sec:qm}

We describe quark matter within a nonlocal chiral quark model that includes scalar and vector quark--antiquark interactions, together with scalar diquark interactions in the color-antitriplet channel, which give rise to the two-flavor color-superconducting (2SC) phase. The effective Euclidean action for two light flavors is~\cite{r3,r5}
\begin{align}
S_E=\int d^4x\,\Big\{&\bar\psi(x)\left(-i\partial\!\!\!/+m_c\right)\psi(x)-\frac{G_S}{2}\,j_S^f(x)\,j_S^f(x)\nonumber\\
&-\frac{G_D}{2}\,\big[j_D^a(x)\big]^\dagger j_D^a(x)+\frac{G_V}{2}\,j_V^\mu(x)\,j_V^\mu(x)\Big\},
\label{eq:action}
\end{align}
where $m_c$ is the current quark mass, equal for $u$ and $d$ quarks. The nonlocal currents are based on a separable approximation to the effective one-gluon-exchange interaction of QCD~\cite{r32,r33},
\begin{align}
j_S^f(x)&=\int d^4z\;g(z)\,\bar\psi\!\left(x+\tfrac{z}{2}\right)\Gamma_f\,\psi\!\left(x-\tfrac{z}{2}\right),\nonumber\\
j_D^a(x)&=\int d^4z\;g(z)\,\bar\psi_C\!\left(x+\tfrac{z}{2}\right)i\gamma_5\tau_2\lambda_a\,\psi\!\left(x-\tfrac{z}{2}\right),\nonumber\\
j_V^\mu(x)&=\int d^4z\;g(z)\,\bar\psi\!\left(x+\tfrac{z}{2}\right)i\gamma^\mu\,\psi\!\left(x-\tfrac{z}{2}\right),
\label{eq:currents}
\end{align}
where $\psi_C(x)=\gamma_2\gamma_4\bar\psi^T(x)$, $\Gamma_f=(1,i\gamma_5\vec\tau)$, and $\lambda_a$ ($a=2,5,7$) are Gell-Mann matrices. The instantaneous form factor $g(z)$ characterizes the nonlocality~\cite{r5}.

The model is treated in the mean-field (MF) approximation after bosonization. The nonvanishing mean fields are the isoscalar scalar and vector fields $\bar\sigma$ and $\bar\omega$ and, after a rotation in color space, the diquark field $\bar\Delta_2\equiv\bar\Delta$, with $\bar\Delta_5=\bar\Delta_7=0$. At temperature $T$ and baryon chemical potential $\mu_B$, the chemical potential of a quark of flavor $f=u,d$ and color $c=r,g,b$ is
\begin{equation}
\mu_{fc}=\frac{\mu_B}{3}+Q_f\,\mu_{Q_q}+T_c\,\mu_8,
\label{eq:muq}
\end{equation}
where $\mu_{Q_q}$ and $\mu_8$ are the electric and color chemical potentials, $Q_u=2/3$, $Q_d=-1/3$, and $T_r=T_g=1/3$, $T_b=-2/3$ are the color charges associated with $\lambda_8$. The vector mean field shifts the quark chemical potentials in a momentum-dependent way~\cite{r37},
\begin{equation}
\tilde\mu_{fc}=\mu_{fc}-g(\vec p)\,\bar\omega .
\label{eq:mutilde}
\end{equation}
Defining $\tilde\mu_c=(\tilde\mu_{uc}+\tilde\mu_{dc})/2$ and $\delta\tilde\mu_c=(\tilde\mu_{uc}-\tilde\mu_{dc})/2$, the MF thermodynamic potential per unit volume reads
\begin{equation}
\Omega^{\rm MF}=\frac{\bar\sigma^2}{2G_S}+\frac{\bar\Delta^2}{2G_D}-\frac{\bar\omega^2}{2G_V}-2\int\frac{d^3\vec p}{(2\pi)^3}\,\xi(\vec p),
\label{eq:omega}
\end{equation}
with
\begin{align}
\xi(\vec p)=\;&2\sum_{\kappa,s=\pm}\left[\frac{\epsilon_r^\kappa}{2}+T\ln\!\left(1+e^{-(\epsilon_r^\kappa+s\,\delta\tilde\mu_r)/T}\right)\right]\nonumber\\
&+\sum_{\kappa,s=\pm}\left[\frac{\bar E_b^\kappa}{2}+T\ln\!\left(1+e^{-(\bar E_b^\kappa+s\,\delta\tilde\mu_b)/T}\right)\right],
\label{eq:xi}
\end{align}
where $\epsilon_r^\pm=\big[(\bar E_r^\pm)^2+g(\vec p)^2\bar\Delta^2\big]^{1/2}$, $\bar E_c^\pm=E\pm\tilde\mu_c$, $E^2=\vec p^{\,2}+M^2(\vec p)$ and $M(\vec p)=m_c+g(\vec p)\,\bar\sigma$. The factor 2 in the first term accounts for the two paired colors, red and green, which are degenerate. The mean fields are determined by the gap equations
\begin{equation}
\frac{\partial\Omega^{\rm MF}}{\partial\bar\Delta}=\frac{\partial\Omega^{\rm MF}}{\partial\bar\sigma}=\frac{\partial\Omega^{\rm MF}}{\partial\bar\omega}=0.
\label{eq:gap}
\end{equation}

To describe stellar matter, the quark phase is supplemented with electrons and electron neutrinos, which we treat as free relativistic Fermi gases. The total pressure of the quark phase is then
\begin{align}
P=&-\Omega^{\rm MF}_{\rm reg}+2T\int\frac{d^3\vec p}{(2\pi)^3}\sum_{\lambda=\pm}\ln\!\left[1+e^{-(\epsilon_e+\lambda\mu_e)/T}\right]\nonumber\\
&+\frac{\munu^4}{24\pi^2}+\frac{\munu^2T^2}{12}+\frac{7\pi^2T^4}{360}.
\label{eq:pq}
\end{align}
The first term is the regularized quark contribution, $\Omega^{\rm MF}_{\rm reg}=\Omega^{\rm MF}-\Omega^{\rm MF}_0$, where the free-quark potential $\Omega^{\rm MF}_0$ is subtracted to remove the ultraviolet divergence of the momentum integral~\cite{r3}. The second term is the contribution of electrons and positrons, with $\epsilon_e=\sqrt{\vec p^{\,2}+m_e^2}$. The last terms correspond to a gas of massless neutrinos and antineutrinos with a single helicity state.

The chemical potentials are not independent. Weak processes such as $d\leftrightarrow u+e^-+\bar\nu_e$ fix the electric chemical potential of the quarks in terms of the lepton ones, $\mu_{Q_q}=\mu_{uc}-\mu_{dc}=\munu-\mu_e$. In addition, bulk quark matter in a compact star must be electrically and color neutral, which requires
\begin{align}
n_Q&=\sum_{c=r,g,b}\left(\frac{2}{3}\,n_{uc}-\frac{1}{3}\,n_{dc}\right)-n_e=0,\nonumber\\
n_8&=\frac{1}{\sqrt3}\sum_{f=u,d}\left(n_{fr}+n_{fg}-2n_{fb}\right)=0.
\label{eq:neutr}
\end{align}
The neutrino chemical potential depends on the lepton condition. In neutrino-free matter the neutrinos escape freely and $\munu=0$, and the neutrino terms of Eq.~(\ref{eq:pq}) are dropped, here and in the hadronic phase. With trapped neutrinos, instead, $\munu$ is determined by the condition that the lepton fraction $\Yl=(n_e+n_{\nu_e})/n_B$ takes a fixed value.

For given $T$ and $\mu_B$, the mean fields $\bar\sigma$, $\bar\Delta$ and $\bar\omega$ and the chemical potentials $\mu_e$, $\mu_8$ and, with trapped neutrinos, $\munu$ are thus obtained by solving the gap equations (\ref{eq:gap}) together with the neutrality conditions (\ref{eq:neutr}), supplemented by the lepton-fraction constraint when neutrinos are trapped. Once this solution is known, the remaining thermodynamic quantities follow from the pressure. The number density of each species is $n_j=\partial P/\partial\mu_j$, which for the neutrinos gives $n_{\nu_e}=(\munu T^2+\munu^3/\pi^2)/6$. The entropy density is $s=\partial P/\partial T$, and the energy density is obtained from the Euler relation,
\begin{equation}
\varepsilon=-P+Ts+\sum_{f,c}\mu_{fc}\,n_{fc}+\mu_e n_e+\munu n_{\nu_e}.
\label{eq:euler}
\end{equation}

To discuss the composition we define the particle fractions $Y_i=n_i/n_B$ for the leptons. For the quarks it is more convenient to use fractions per quark, $Y_f=n_f/(n_u+n_d)=n_f/(3n_B)$, where $n_f=\sum_c n_{fc}$ is the density of flavor $f$ summed over colors. With this normalization $Y_u+Y_d=1$, and the electric neutrality condition of Eq.~(\ref{eq:neutr}) takes the simple form $2Y_u-Y_d=Y_e$.

For the nonlocality we use a Gaussian form factor, $g(\vec p)=\exp(-\vec p^{\,2}/\Lambda^2)$. The cutoff $\Lambda=885.47$~MeV, the current quark mass $m_c=2.29$~MeV and the scalar coupling $G_S=9.92$~GeV$^{-2}$ are fixed so as to reproduce the pion mass and decay constant, and lead to a vacuum value of the scalar mean field $\bar\sigma=329.8$~MeV~\cite{r5}. The diquark and vector couplings are not constrained by vacuum phenomenology, and we treat their ratios to the scalar coupling, $\eta_D=G_D/G_S$ and $\eta_V=G_V/G_S$, as free parameters, which are scanned in Sec.~\ref{sec:cold}.

Finally, we include a constant bag pressure $B$ in the quark phase, through the replacements $P\to P-B$ and $\varepsilon\to\varepsilon+B$. We use it only as a controlled way to shift the quark pressure with respect to the hadronic one, in the spirit of the MIT bag model~\cite{r38}. This is needed because, with vector repulsion, the pressure of the quark phase is in many cases too high compared with the hadronic one, and the two EOSs do not cross at the densities relevant for neutron stars. A constant $B$ is the minimal modification that allows the crossing without introducing density- or temperature-dependent parameters. Since $B$ does not enter the gap equations, it leaves the mean fields, and hence the composition of the quark phase, unchanged. For the same reason, it does not affect the number or entropy densities. Consequently, the quark isentropes in the $(\mu_B,T)$ plane are independent of the bag constant, which only shifts the location of the hadron--quark transition. As with $\eta_D$ and $\eta_V$, its value is varied in Sec.~\ref{sec:cold}.

\subsection{Hadronic EOS}
\label{sec:hm}

The hadronic phase is described within the density-dependent relativistic mean-field (DDRMF) model with the DD2 parametrization~\cite{r27}, including the baryon octet. Details of the baseline model can be found in Refs.~\cite{r3,r5,r39}. Here we extend it with the hidden-strangeness vector meson $\phi$, which couples only to hyperons. We refer to this hyperonic EOS as DD2H, and to the same model restricted to nucleons as DD2N. The baryonic pressure is
\begin{align}
P_B=&\sum_b\frac{\gamma_b}{3}\int\frac{d^3p}{(2\pi)^3}\,\frac{p^2}{E_b^*}\left[f_{b-}(p)+f_{b+}(p)\right]-\frac12 m_\sigma^2\bar\sigma^2\nonumber\\
&+\frac12 m_\omega^2\bar\omega^2+\frac12 m_\rho^2\bar\rho^2+\frac12 m_\phi^2\bar\phi^2+n_B\,e_R,
\label{eq:ph}
\end{align}
where $b=n,p,\Lambda,\Sigma^{\pm,0},\Xi^{-,0}$, $\gamma_b=2$ is the spin degeneracy, $f_{b\mp}$ are the Fermi--Dirac distributions of baryons and antibaryons, and $e_R$ is the rearrangement term. The leptonic contribution is the same as in the quark phase, without neutrinos in neutrino-free matter. The $\phi$ meson enters the effective baryon chemical potentials,
\begin{equation}
\mu_b^*=\mu_b-g_{\omega b}\,\bar\omega-g_{\rho b}\,I_{3b}\,\bar\rho-g_{\phi b}\,\bar\phi-e_R,
\label{eq:mustar}
\end{equation}
where $\mu_b=\mu_B-q_b(\mu_e-\munu)$ for a baryon of electric charge $q_b$ in $\beta$ equilibrium, and its mean field is given by $m_\phi^2\bar\phi=\sum_b g_{\phi b}\,n_b$, with $m_\phi=1019.455$~MeV. The equations for $\bar\sigma$, $\bar\omega$ and $\bar\rho$ are those of the baseline model. Here $I_{3b}$ is the isospin projection ($I_3=\pm1/2$ for nucleons) and $g_{\rho b}=x_{\rho b}\Gamma_\rho(n_B)$, with $\Gamma_\rho(n_0)=7.254$, i.e., twice the value of Ref.~\cite{r27}, which is defined for $\tau_3=\pm1$; we take $x_{\rho N}=x_{\rho\Sigma}=x_{\rho\Xi}=1$ and $x_{\rho\Lambda}=0$, i.e., a universal coupling to isospin. The $\phi$ couplings are density independent, $g_{\phi b}=x_{\phi b}\,g_{\omega N}(n_0)$, so the rearrangement term is not modified, and $x_{\phi N}=0$.

In the baseline model hyperons interact through $\sigma$, $\omega$ and $\rho$ exchange, with couplings constrained by hypernuclear data at saturation. Once they appear, they replace high-momentum nucleons by low-momentum hyperons and soften the EOS. The $\phi$ meson adds a repulsion among hyperons at high density~\cite{r1,r7,r40}. Since there are no hyperons at $n_0$, it modifies neither the saturation properties nor the hyperon potentials $U_Y(n_0)$, and acts only in the hyperon-rich regime. We use the SU(6) flavor symmetry couplings with ideal mixing, $x_{\phi\Lambda}=x_{\phi\Sigma}=\sqrt2/3\simeq0.471$ and $x_{\phi\Xi}=2\sqrt2/3\simeq0.943$. The vector couplings to the $\omega$ are also the SU(6) ones, $x_{\omega\Lambda}=x_{\omega\Sigma}=2/3$ and $x_{\omega\Xi}=1/3$, and the scalar couplings are fixed by the potentials $U_\Lambda(n_0)=-28$~MeV, $U_\Sigma(n_0)=+30$~MeV and $U_\Xi(n_0)=-20$~MeV in symmetric matter, including the rearrangement contribution, which give $x_{\sigma\Lambda}=0.6154$, $x_{\sigma\Sigma}=0.4740$ and $x_{\sigma\Xi}=0.3259$. With these couplings the cold, neutrino-free DD2H EOS reaches $M_{\max}^{\rm HM}=2.08\,\Msun$ (Sec.~\ref{sec:cold}), so no enhancement of the $\phi$ coupling beyond SU(6), as in the SU(3)-based schemes of Refs.~\cite{r40,r41,r42}, is needed.

To solve the Tolman--Oppenheimer--Volkoff (TOV) equations, the core EOS has to be complemented with a description of the low-density outer layers of the star. We use a cold crust in which the outer part follows the BSk22 functional~\cite{r43} and the inner part is obtained from a self-consistent Thomas--Fermi calculation~\cite{r44}. The table, taken from the CompOSE repository\footnote{\url{https://compose.obspm.fr/eos/217}}, is joined to the core EOS at the crust--core transition density $n_B=0.067$~fm$^{-3}$. The crust enters only the TOV equations, and all the thermodynamic quantities discussed in this work are computed with the core EOS alone.

The same zero-temperature crust is attached to all the isentropic sequences. The quantities we focus on, namely the conditions at the hadron--quark transition, the onset mass of deconfinement and the maximum mass, are fixed by the central densities and are practically insensitive to the low-density region, which contains a small fraction of the stellar mass. Moreover, since the same crust is used for all the sequences, it does not affect the comparisons between sets A and B, between hyperonic and nucleonic matter, or between the two lepton conditions. The cold crust only serves to define the stellar surface. Its main limitation concerns the radius. Finite-temperature calculations show that the crust--core transition density decreases with temperature and that clusters dissolve above $T\simeq7$~MeV, so a cold crust underestimates the thermal inflation of the star~\cite{r45}. This mainly affects the hot hadronic branches at large $\snb$, whose stars are the most extended ones, and the radii of these configurations are likely underestimated (Sec.~\ref{sec:mr}).

\section{Parameter selection in cold matter}
\label{sec:cold}

\subsection{Scan of the quark-model parameters}
\label{sec:scan}

We start with cold, neutrino-free matter in $\beta$ equilibrium. We computed 65 QM EOSs for pairs of couplings with $\eta_D=0.9$--1.3 and $\eta_V\le1.5$, in steps of 0.1, with the lowest $\eta_V$ decreasing from 0.5 for $\eta_D=0.9$ to 0.1 for $\eta_D=1.3$, and combined each of them with the DD2H EOS for bag pressures $B=0$--50~\MeVfm\ in steps of 1~\MeVfm. For each combination $(\eta_D,\eta_V,B)$ we look for the hadron--quark transition with the Maxwell construction of Sec.~\ref{sec:eos}, $p_{\rm HM}(\mutr)=p_{\rm QM}(\mutr)-B$, and solve the TOV equations for the resulting hybrid EOS. We keep the combinations that satisfy the following criteria: the transition takes place at a non-negligible pressure, the onset of deconfinement lies on the stable hadronic branch, and the maximum mass is compatible with the massive pulsars PSR J1614$-$2230, PSR J0348+0432 and PSR J0740+6620, with masses $1.908\pm0.016$, $2.01\pm0.04$ and $2.08\pm0.07\,\Msun$~\cite{r46,r47,r48,r49}, for which we adopt the conservative bound $M_{\max}\ge1.95\,\Msun$, close to the lower edge of the $2\sigma$ interval of the heaviest of them. A total of 348 combinations pass these filters, none of them with $\eta_D=0.9$.

The properties of the hadronic EOS alone are listed in Table~\ref{tab:sets}. Hyperons appear in the order $\Lambda$, $\Xi^-$, $\Sigma^-$ (Fig.~\ref{fig:fracT0}); taking $Y_i>10^{-3}$ as the onset, the $\Lambda$ appears at $\mu_B=1107$~MeV, i.e., $n_B=2.08\,n_0$. In what follows we take $\mu_B^{\rm hyp}=1.1$~GeV as the threshold that separates transitions with and without hyperons in the hadronic phase.

\subsection{Speed of sound}
\label{sec:cs2}

We define the squared speed of sound as the adiabatic derivative $c_s^2=(\partial p/\partial\varepsilon)_{s/n_B}$, taken at fixed entropy per baryon and, with trapped neutrinos, at fixed lepton fraction. In cold matter it reduces to $c_s^2=dp/d\varepsilon$, which in neutrino-free $\beta$-equilibrated matter, using $dp=n_B\,d\mu_B$ and $d\varepsilon=\mu_B\,dn_B$, can be written as $c_s^2=d\ln\mu_B/d\ln n_B$.

\begin{figure}[tbp]
\includegraphics[width=\columnwidth]{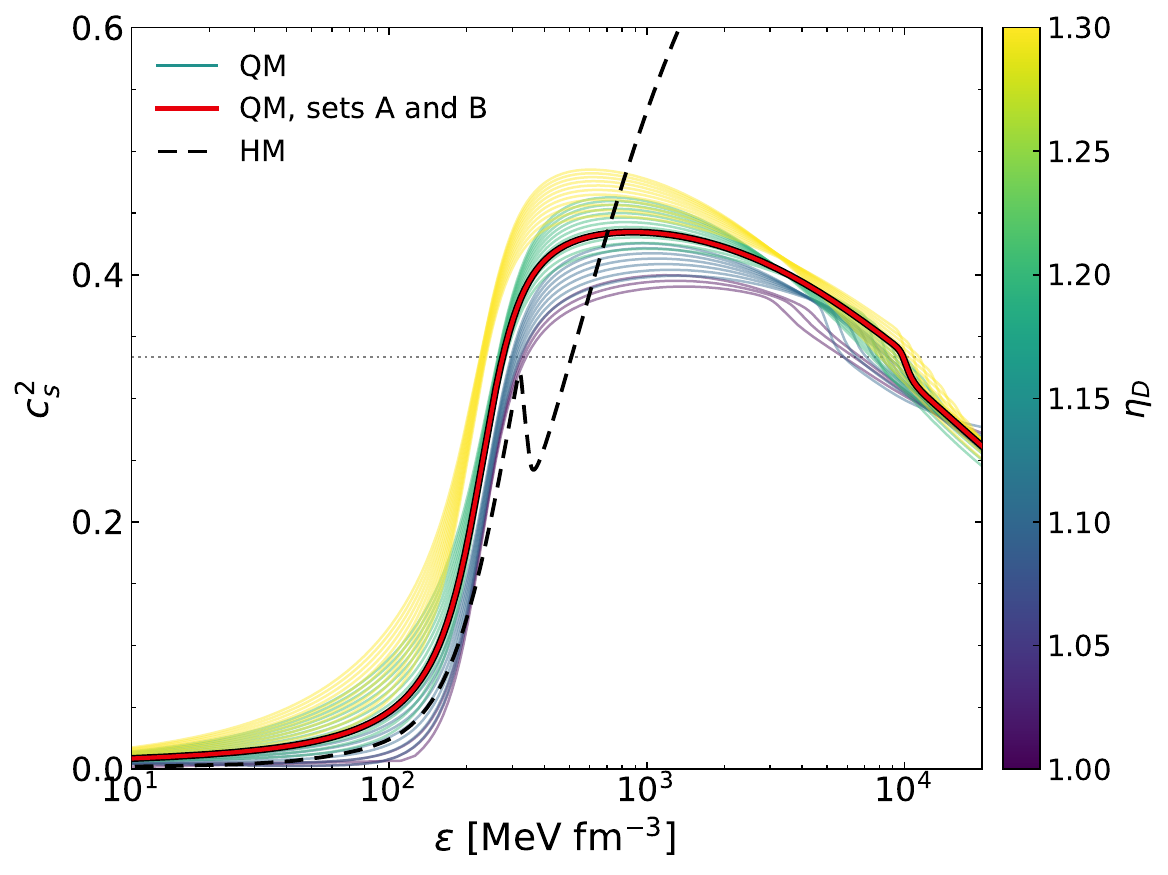}
\caption{Squared speed of sound of the quark phase alone in cold matter, as a function of the energy density, for the $(\eta_D,\eta_V)$ pairs that appear in the selected hybrid EOSs (color scale: $\eta_D$). The red curve corresponds to sets A and B, which share the quark phase. The dashed curve is the hadronic EOS (DD2H), and the dotted line marks the conformal limit $c_s^2=1/3$.}
\label{fig:cs2}
\end{figure}

The nonlocal vector current has its most visible effect on the speed of sound of the quark phase, shown in Fig.~\ref{fig:cs2} for the QM EOSs (solid lines), without the Maxwell construction. Since $B$ only shifts $p$ and $\varepsilon$ by opposite constants, $c_s^2(\varepsilon)$ is just displaced by $B$ along the $\varepsilon$ axis, and Fig.~\ref{fig:cs2} is shown for $B=0$. In all cases $c_s^2$ rises steeply where chiral symmetry is partially restored and reaches a maximum above the conformal limit, which grows with $\eta_D$. At higher densities $c_s^2$ decreases and crosses the conformal value from above at $\varepsilon\sim10^4$~\MeVfm. This decrease is a direct consequence of the nonlocality. At $T=0$, neglecting the pairing and the quark mass, the Fermi surface condition $\mu_B/3=k_F+g(k_F)\,\bar\omega$, where $g(k_F)\,\bar\omega$ is the vector shift of Eq.~(\ref{eq:mutilde}) at the Fermi surface, gives
\begin{equation*}
c_s^2-\frac13=\frac{3\,g(k_F)\,\bar\omega}{\mu_B}\left(\frac{d\ln\bar\omega}{d\ln n_B}-\frac13-\frac{2k_F^2}{3\Lambda^2}\right),
\end{equation*}
where the last term comes from the Gaussian form factor, $d\ln g(k_F)/d\ln n_B=-2k_F^2/(3\Lambda^2)$. For a local vector current $g\equiv1$, this term is absent, and $\bar\omega=G_V\,n_q$, with $n_q=3n_B$, gives $d\ln\bar\omega/d\ln n_B=1$; the vector contribution to $p$ and $\varepsilon$, $\propto n_B^2$, dominates over the kinetic one, and $c_s^2$ tends to the causal limit. In the nonlocal model only quarks with momenta $p\lesssim\Lambda$ feel the vector repulsion: $\bar\omega$ saturates at a value $\propto G_V\Lambda^3$ once $k_F\gtrsim\Lambda$, so that $d\ln\bar\omega/d\ln n_B\to0$ and the bracket becomes negative, while the prefactor vanishes with $g(k_F)$. Hence $c_s^2$ approaches $1/3$ from below, as in perturbative QCD~\cite{r58,r59} and in other nonlocal chiral quark models with a momentum-dependent vector repulsion~\cite{r60}. The change of sign occurs for $k_F\sim\Lambda$, consistent with the crossing in Fig.~\ref{fig:cs2}, and the same argument applies to the diquark pairing; the small kinks of the curves at $\varepsilon\gtrsim10^4$~\MeVfm\ appear where the diquark gap vanishes.

The decrease, however, takes place far beyond the densities reached in stable stars: for sets A and B, $c_s^2=0.43$ at the center of the maximum-mass star ($n_B\simeq6\,n_0$), very close to its maximum. At the chemical potentials where $c_s^2$ drops below 1/3 a two-flavor description is not reliable, since strange quarks would be expected to appear well before.

The hadronic $c_s^2$ (dashed line) increases monotonically up to the hyperon
onset, where it drops abruptly, and then rises again above $1/2$ owing to the vector repulsion, including that of the $\phi$ meson. Below the hyperon onset it remains smaller than the quark $c_s^2$ of sets A and B and of most of the other quark EOSs, whereas above the onset it increases rapidly and exceeds the quark curves.

\subsection{Transition point and size of the quark core}
\label{sec:core}

\begin{figure*}[tbp]
\includegraphics[width=\textwidth]{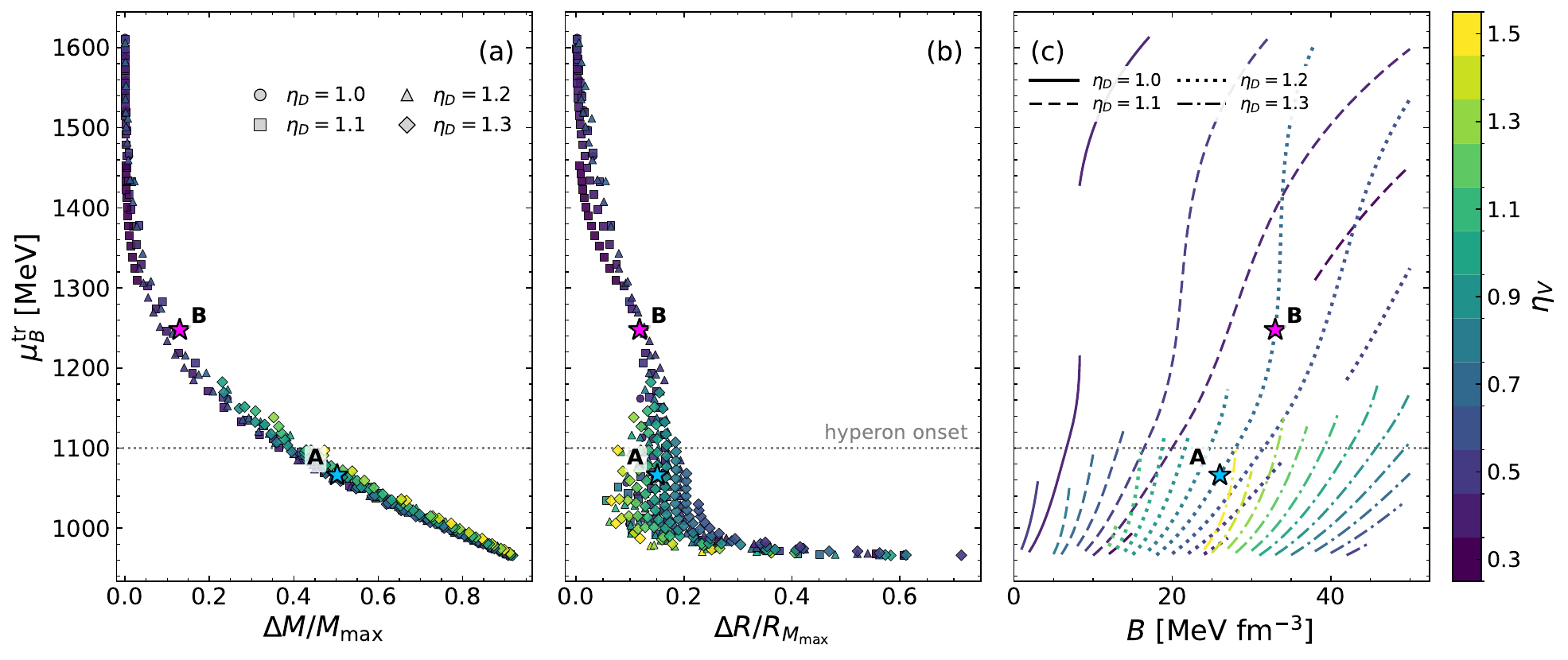}
\caption{Transition chemical potential $\mutr$ of the 348 hybrid EOSs that pass the selection criteria, as a function of (a) the relative mass of the hybrid branch, $\Delta M/M_{\max}$, with $\Delta M=M_{\max}-M_{\rm onset}$, (b) its relative radius extent, $\Delta R/R_{M_{\max}}$, with $\Delta R=R_{\rm onset}-R(M_{\max})$, and (c) the bag pressure $B$. In (a) and (b) the symbol shape indicates $\eta_D$; in (c) each curve corresponds to a pair $(\eta_D,\eta_V)$ with the line style indicating $\eta_D$. The color scale gives $\eta_V$. The horizontal dotted line is the hyperon onset, and the stars mark sets A and B.}
\label{fig:scan}
\end{figure*}

The main result of the scan is summarized in Fig.~\ref{fig:scan}. Of the 348 cases, 218 deconfine below the hyperon threshold and 130 above it. Panel (a) shows that the relative mass of the hybrid branch, $\Delta M/M_{\max}$, is essentially a function of $\mutr$, with a small scatter in $(\eta_D,\eta_V,B)$. It decreases monotonically, from the earliest transitions, where the onset takes place in very light stars, to zero for $\mutr\gtrsim1.45$~GeV, where deconfinement happens at the end of the hadronic sequence and the star becomes unstable as soon as the quark phase appears. The hyperon threshold falls at $\Delta M/M_{\max}\simeq0.4$, so transitions below it give a large quark core and transitions above it a smaller one. Only those not far above the threshold, $\mutr\lesssim1.25$~GeV, combine a hyperonic hadronic phase with a quark branch that is not negligible.

The reason is that $M_{\rm onset}$ is a property of the hadronic sequence, which grows monotonically with $\mutr$, while the maximum mass varies comparatively little. The maximum mass is almost independent of the transition point and is set by the quark couplings. The maximum mass increases with the vector coupling, which stiffens the quark phase, decreases with the diquark coupling, and is insensitive to the bag pressure. The decrease with $\eta_D$ is not due to a lower speed of sound of the quark phase, whose maximum actually grows with $\eta_D$ (Fig.~\ref{fig:cs2}). This separation of roles is the basis of the choice of sets in Sec.~\ref{sec:sets}: at fixed $(\eta_D,\eta_V)$, $B$ moves the transition along the hadronic sequence while leaving $M_{\max}$ practically unchanged.

Panel (b) shows the radial extent of the hybrid branch. Below the threshold most cases have moderate values, with a long tail for the earliest transitions, whose hybrid branches start at very low masses and large radii. Above the threshold $\Delta R/R_{M_{\max}}$ drops quickly to zero, following $\Delta M$.

Panel (c) shows how the transition moves with $B$ for fixed couplings. Each curve is $B(\mu_B)=p_{\rm QM}(\mu_B)-p_{\rm HM}(\mu_B)$, so its slope is the density jump at the transition, $dB/d\mutr=n_B^{\rm QM}-n_B^{\rm HM}$. Below the threshold the curves are tilted, and $\mutr$ changes typically by $\sim7$--30~MeV per \MeVfm\ of $B$; above it they become almost vertical, which means that the two pressures run nearly parallel and the density jump is small. In this region a change of a few \MeVfm\ in $B$ moves the transition by hundreds of MeV in $\mu_B$, and the gaps in some of the curves correspond to values of $B$ for which the two EOSs do not cross, or the crossing does not pass the filters. Increasing $\eta_V$ at fixed $\eta_D$ and $B$ stiffens the quark phase and moves the transition to larger $\mu_B$, which is compensated by a smaller $B$; at fixed $B$, larger $\eta_D$ requires larger $\eta_V$.

\subsection{EOS and stellar properties}
\label{sec:stars0}

\begin{figure}[tbp]
\includegraphics[width=\columnwidth]{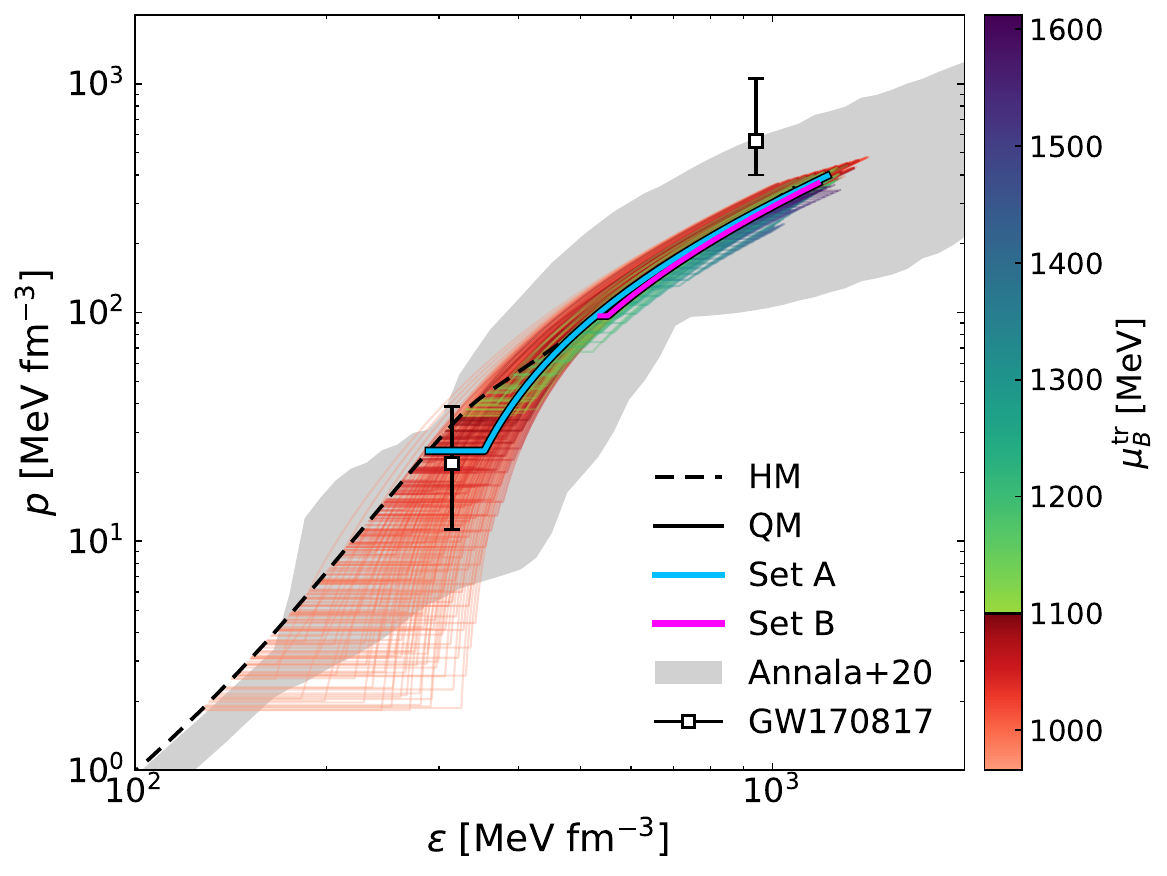}
\caption{Pressure as a function of the energy density in cold matter for the hybrid EOSs of Fig.~\ref{fig:scan} (color scale: $\mutr$, with a change of palette at the hyperon onset; solid lines) and for the hadronic EOS (dashed line). The horizontal segments are the Maxwell plateaus. Sets A and B are highlighted. The gray band is the region allowed by chiral effective field theory, perturbative QCD, $M_{\max}\ge1.97\,\Msun$ and $70<\Lambda_{1.4}<580$~\cite{r50}, and the symbols with error bars are the GW170817 constraints on the pressure at two and six times the nuclear saturation density, at the 90\% level~\cite{r51}, placed at the corresponding rest-mass energy densities, $\varepsilon\simeq314$ and 943~\MeVfm.}
\label{fig:peps}
\end{figure}

The hybrid EOSs are shown in Fig.~\ref{fig:peps}. Transitions below the hyperon threshold have their plateaus at low pressure, $p_{\rm tr}\lesssim35$~\MeVfm, with a large relative jump in $\varepsilon$, and, because of this jump, the quark branches lie below the hadronic curve right after the plateau and approach it at higher energy densities. Transitions above the threshold have their plateaus at higher pressures, with a small jump, and their quark branches are almost indistinguishable from the hadronic EOS in this representation.

\begin{figure}[tbp]
\includegraphics[width=\columnwidth]{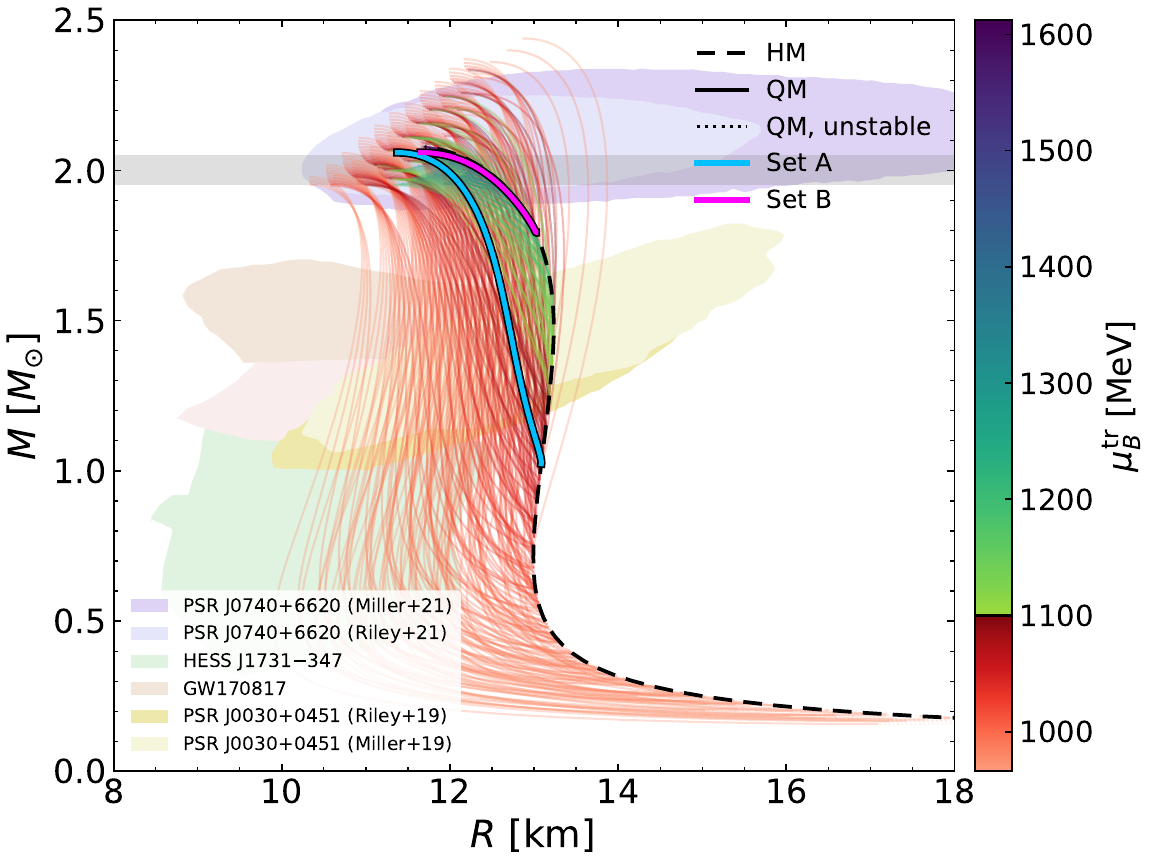}
\caption{Mass--radius relations in cold matter for the hybrid EOSs of Fig.~\ref{fig:scan} (same color scale as Fig.~\ref{fig:peps}; solid lines) and for the hadronic EOS (dashed line). Dotted segments are unstable configurations. Shaded regions are the constraints from PSR J0740+6620~\cite{r52,r53}, PSR J0030+0451~\cite{r54,r55}, GW170817~\cite{r51,r56} and HESS J1731$-$347~\cite{r57}; the gray band marks $M=2.00\pm0.05\,\Msun$, whose lower edge is the bound $M_{\max}\ge1.95\,\Msun$ adopted in Sec.~\ref{sec:scan}.}
\label{fig:mr0}
\end{figure}

The mass--radius relations of Fig.~\ref{fig:mr0} show the same separation. Transitions below the threshold leave the hadronic curve at low or intermediate masses and bend toward smaller radii, reducing $R_{1.4}$ with respect to the hadronic EOS. The ones with the lowest $\mutr$ depart from the hadronic curve below $0.5\,\Msun$ and develop extended branches at large radii, the low-mass tail of panel (b) of Fig.~\ref{fig:scan}, which makes them less attractive. Transitions above the threshold mostly follow the hadronic curve up to masses above $1.4\,\Msun$, so the radii of canonical stars are those of the hadronic EOS and only the most massive stars are modified, with maximum masses at slightly larger radii than the hadronic one. All sequences reach the PSR J0740+6620 region. A hybrid branch with a small $\Delta M$ is also short in radius, so the cases above the threshold are only distinguishable from a purely hadronic star in a narrow mass window close to $M_{\max}$.

\begin{figure}[tbp]
\includegraphics[width=\columnwidth]{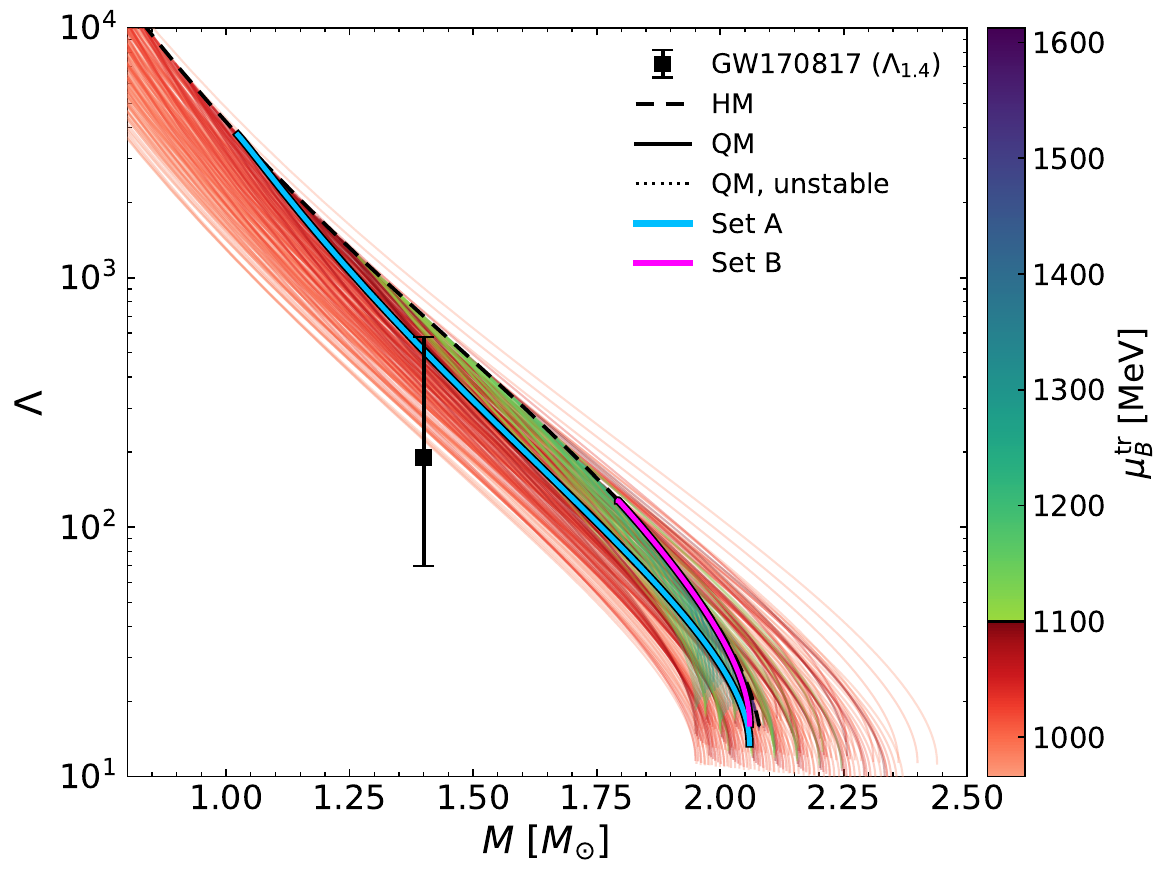}
\caption{Dimensionless tidal deformability as a function of the mass in cold matter, for the same EOSs and color scale as in Fig.~\ref{fig:mr0}. The symbol with error bar is the GW170817 constraint on $\Lambda_{1.4}$~\cite{r51}.}
\label{fig:tidal}
\end{figure}

The tidal deformability (Fig.~\ref{fig:tidal}) follows the radius. The hadronic EOS gives a value of $\Lambda_{1.4}$ above the upper limit of the GW170817 interval, $\Lambda_{1.4}=190^{+390}_{-120}$~\cite{r51}. Transitions below the threshold reduce $\Lambda_{1.4}$, and most of them fall within the GW170817 interval, whereas most transitions above it keep the hadronic value. A hyperonic EOS stiff enough to support $2\,\Msun$ gives a large $\Lambda_{1.4}$, and an early deconfinement can reduce it. Conversely, if deconfinement takes place only in massive stars, as for set B, canonical stars are purely hadronic and precise measurements of $R_{1.4}$ and $\Lambda_{1.4}$ constrain the onset mass of the quark core.

\subsection{Selection of sets A and B}
\label{sec:sets}

\begin{figure}[tbp]
\includegraphics[width=\columnwidth]{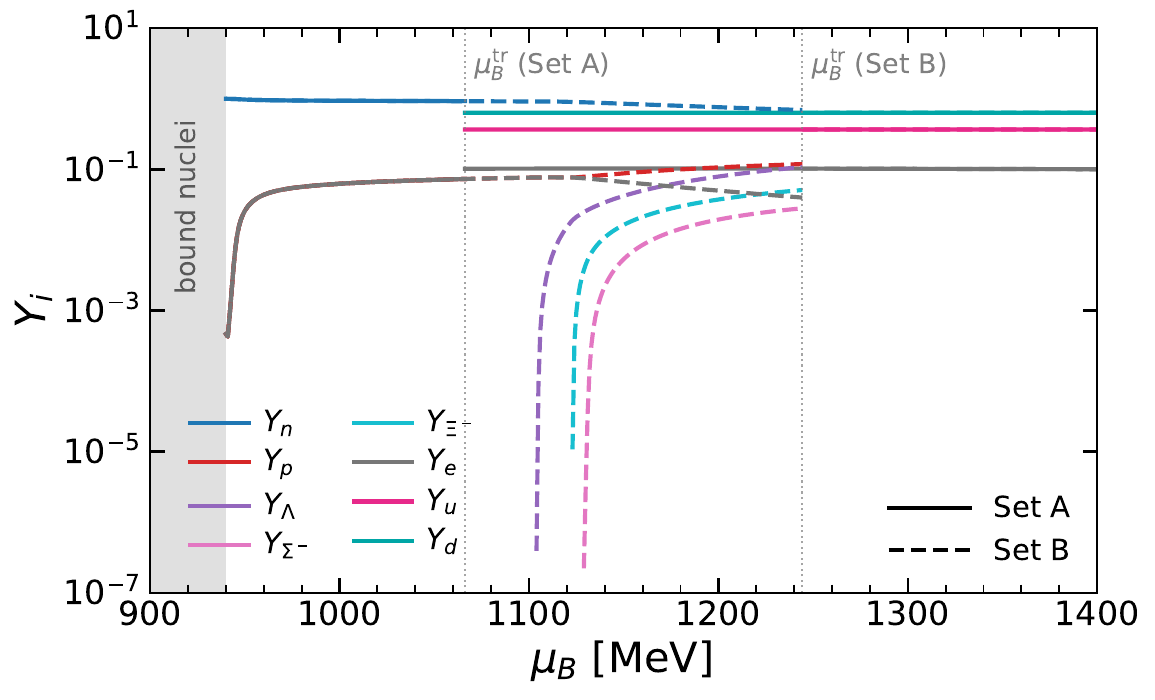}
\caption{Particle fractions as functions of $\mu_B$ for the hybrid EOSs of sets A (solid) and B (dashed) in cold matter. In the quark phase $Y_u$ and $Y_d$ are fractions per quark. The vertical dotted lines indicate the transition chemical potentials. The shaded band marks $\mu_B<m_n$, below the onset of homogeneous matter, where matter in the star is in the form of bound nuclei (crust).}
\label{fig:fracT0}
\end{figure}

\begin{table*}[tbp]
\caption{Parameters and cold-matter properties of sets A and B and of the hadronic EOS, with the hyperonic (DD2H, upper block) and nucleonic (DD2N, lower block) parametrizations: couplings $\eta_D$ and $\eta_V$, bag pressure $B$ and pressure at the transition $p_{\rm tr}$ (both in \MeVfm), transition chemical potential $\mutr$ (MeV), baryon densities of the hadronic and quark phases at the transition (units of $n_0=0.16$~fm$^{-3}$), mass (in $\Msun$) and radius (in km) at the onset of deconfinement and at the maximum of the sequence, radius and tidal deformability of a $1.4\,\Msun$ star, and total hyperon fraction $Y_{\rm hyp}$ of the hadronic phase at the transition.}
\label{tab:sets}
\begin{ruledtabular}
\begin{tabular}{lcccccccccccccc}
 & $\eta_D$ & $\eta_V$ & $B$ & $p_{\rm tr}$ & $\mutr$ & $n_B^{\rm HM}/n_0$ & $n_B^{\rm QM}/n_0$ & $M_{\rm onset}$ & $R_{\rm onset}$ & $M_{\max}$ & $R(M_{\max})$ & $R_{1.4}$ & $\Lambda_{1.4}$ & $Y_{\rm hyp}$\\
\hline
DD2H & -- & -- & -- & -- & -- & -- & -- & -- & -- & 2.08 & 11.44 & 13.21 & 702 & --\\
Set A & 1.20 & 0.70 & 26 & 24.81 & 1066.2 & 1.84 & 2.22 & 1.02 & 13.07 & 2.06 & 11.37 & 12.75 & 512 & 0\\
Set B & 1.20 & 0.70 & 33 & 95.14 & 1244.5 & 3.14 & 3.23 & 1.79 & 13.03 & 2.06 & 11.65 & 13.21 & 702 & 0.19\\
\hline
DD2N & -- & -- & -- & -- & -- & -- & -- & -- & -- & 2.42 & 11.90 & 13.22 & 703 & --\\
Set A & 1.20 & 0.70 & 26 & 24.81 & 1066.2 & 1.84 & 2.22 & 1.02 & 13.07 & 2.06 & 11.37 & 12.75 & 512 & --\\
Set B & 1.20 & 0.70 & 33 & 65.63 & 1183.9 & 2.47 & 2.87 & 1.66 & 13.26 & 2.06 & 11.65 & 13.22 & 703 & --\\
\end{tabular}
\end{ruledtabular}
\end{table*}

Guided by the scan, we choose two sets with the same quark couplings, $\eta_D=1.2$ and $\eta_V=0.7$, and different bag pressures (Table~\ref{tab:sets}). Set A, with $B=26$~\MeVfm, deconfines below the hyperon threshold, and set B, with $B=33$~\MeVfm, above it. Since the gap equations do not depend on $B$, the two sets share the quark phase, including its composition and its speed of sound as a function of $\mu_B$, and they have the same maximum mass, $M_{\max}=2.06\,\Msun$, slightly below the hadronic one. Any difference between them is due only to the location of the transition, and not to a change of the stiffness of the quark phase.

For $(\eta_D,\eta_V)=(1.2,0.7)$, the cases that pass the filters have $B=18$--38~\MeVfm; over this range $M_{\rm onset}$ grows from 0.18 to $2.08\,\Msun$, while $M_{\max}$ stays between 2.05 and $2.13\,\Msun$. The value of $B$ for each set is chosen as follows. For set A we require a hadronic phase free of hyperons and a hybrid branch that contains the canonical stars. With $B=26$~\MeVfm\ the transition lies 41~MeV below the $\Lambda$ onset, and deconfinement starts well below $1.4\,\Msun$, leaving a large hybrid branch whose $\Lambda_{1.4}$ lies within the GW170817 interval. For set B we want the hadronic phase well inside the hyperonic regime while keeping a quark branch that is not negligible. With $B=33$~\MeVfm\ the transition takes place well above the $\Lambda$ onset density, with $\Delta M/M_{\max}=0.13$. Accordingly, the density jump of set B is much smaller than that of set A (Table~\ref{tab:sets}). The canonical stars of set B are hadronic, with $R_{1.4}$ and $\Lambda_{1.4}$ equal to the DD2H values.

The lower block of Table~\ref{tab:sets} gives the same quantities for the nucleonic DD2N EOS. Set A is unchanged, since it deconfines before the hyperons appear. Without hyperons the hadronic pressure of set B is larger, so the transition moves to lower chemical potential and density, and deconfinement starts in lighter stars. The maximum mass is still fixed by the quark phase, well below that of the pure DD2N EOS.

The particle fractions of Fig.~\ref{fig:fracT0} show the difference in composition. For set A the hadronic phase contains only nucleons and electrons up to the transition. For set B the $\Lambda$, $\Xi^-$ and $\Sigma^-$ fractions grow steeply above $\mu_B\simeq1.1$~GeV, and at the transition 19\% of the baryons are hyperons. The negatively charged hyperons replace electrons in neutralizing the protons, and $Y_e$ is lower at the transition of set B than at that of set A. In the quark phase the composition is the same for both sets and almost independent of $\mu_B$: $Y_u\simeq0.37$ and $Y_e\simeq0.10$. The 2SC pairing of red and green $u$ and $d$ quarks favors equal densities of both flavors, so more electrons are needed to keep the phase neutral, and $Y_e$ jumps upward at the transition.

\section{Finite-entropy results}
\label{sec:hot}

Using sets A and B, we now build isentropic hybrid EOSs for $\snb=1$--5 and two lepton conditions: trapped neutrinos with $\Yl=0.4$, and neutrino-free ($\munu=0$) matter. These are limiting cases, corresponding to matter in which neutrinos are trapped and matter from which they have escaped, and the entropy range spans the moderate values expected in proto-neutron stars and the higher ones reached in supernovae and merger remnants. Combinations of high $\snb$ with a given lepton content should be read as a systematic survey of the thermodynamic conditions rather than as specific astrophysical scenarios. For comparison, every calculation is repeated with the nucleonic DD2N EOS. Since sets A and B share the quark phase, the quark isentropes and the chiral and 2SC lines are the same for both, and the sets differ only in the location of the hadron--quark boundary.

\subsection{Phase diagrams and equations of state}
\label{sec:phd}

\begin{figure*}[tbp]
\includegraphics[width=0.82\textwidth]{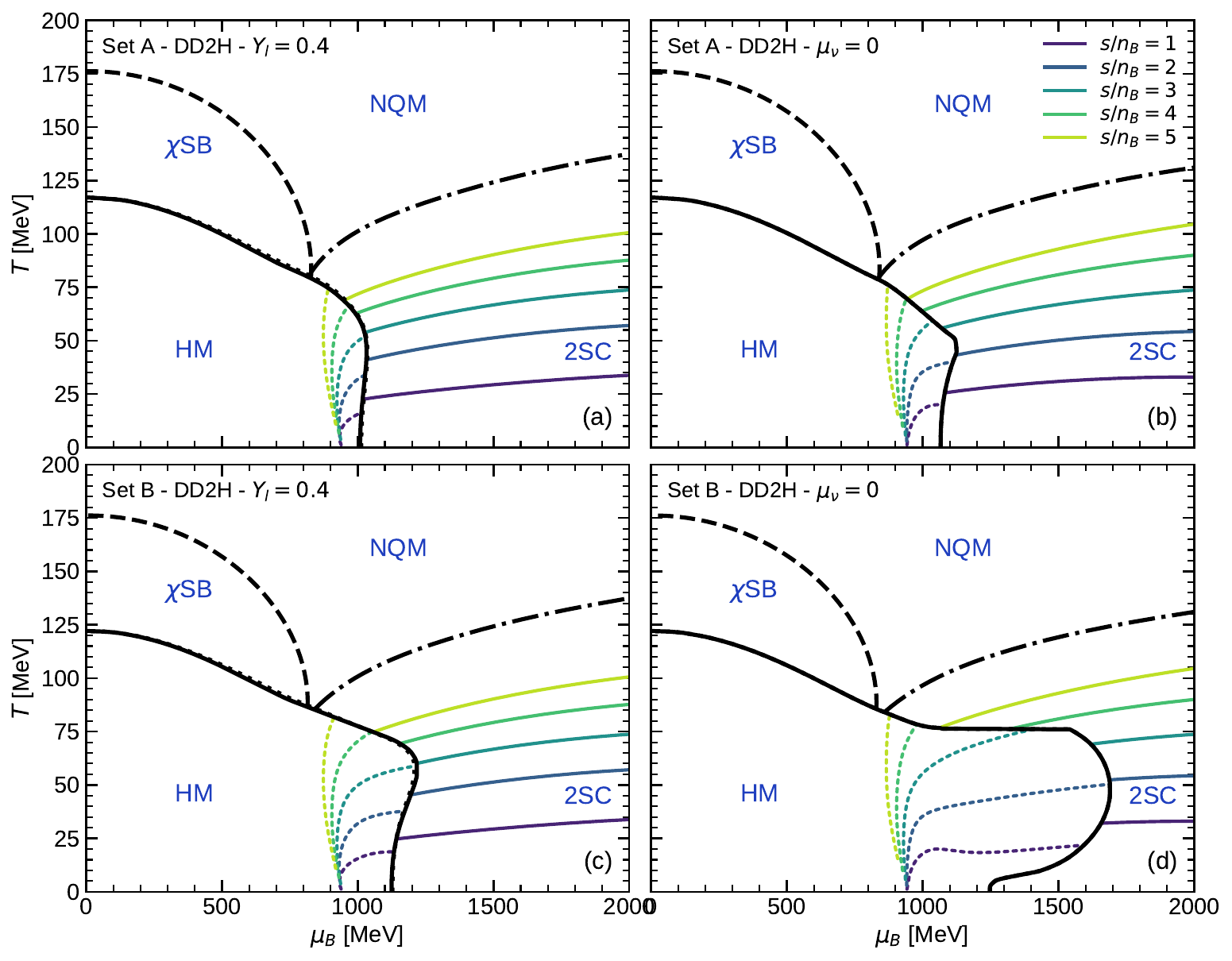}
\caption{Phase diagrams in the $(\mu_B,T)$ plane for set A (top row) and set B (bottom row), with $\Yl=0.4$ (left column) and $\munu=0$ (right column), using the DD2H EOS. The thick black lines are the hadron--quark boundary (Maxwell construction at fixed $T$), with the hadronic (dotted) and quark (solid) sides; dashed line: chiral transition of the quark phase; dash-dotted line: 2SC transition. Colored lines: isentropes $\snb=1$--5, dotted in the hadronic phase and solid in the quark phase. The labels indicate the hadronic phase (HM) and the quark phases with broken chiral symmetry ($\chi$SB), normal quark matter (NQM) and 2SC pairing (2SC).}
\label{fig:phdmu}
\end{figure*}

\begin{figure*}[tbp]
\includegraphics[width=0.82\textwidth]{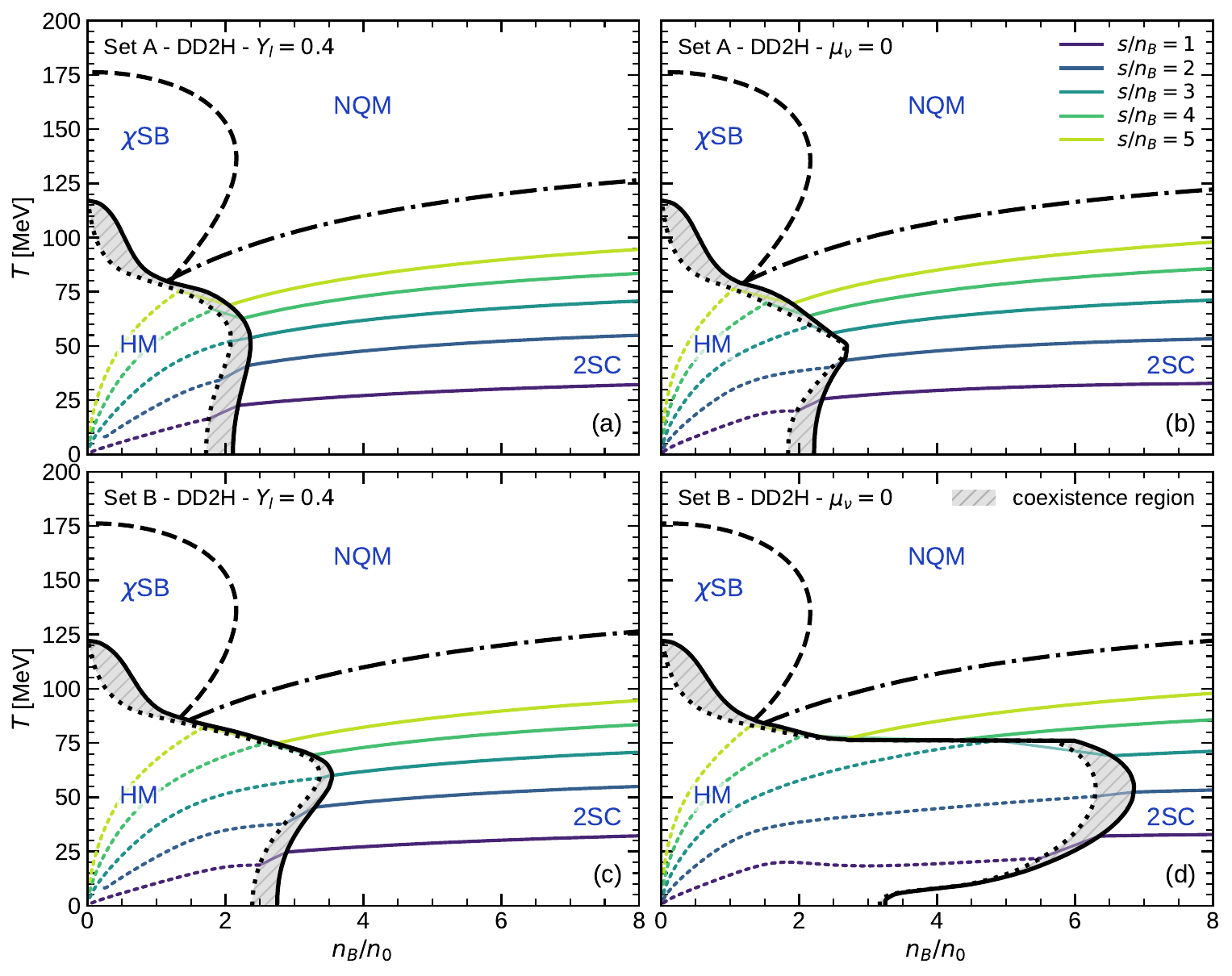}
\caption{Same as Fig.~\ref{fig:phdmu} in the $(n_B/n_0,T)$ plane, where the first-order transition becomes a shaded coexistence region bounded by the hadronic (dotted) and quark (solid) boundaries. The thin segments joining the isentropes across the coexistence region are the mixed phases of Eq.~(\ref{eq:mix}).}
\label{fig:phdn}
\end{figure*}

Figures~\ref{fig:phdmu} and~\ref{fig:phdn} show the phase diagrams of both sets with the DD2H EOS. The chiral transition of the quark phase is a crossover at all temperatures, and the 2SC line rises from its intersection with the chiral line toward higher temperatures at large $\mu_B$, slightly higher with trapped neutrinos. Both lines are properties of the quark phase alone and are therefore common to the two sets. The hadron--quark boundary reaches $\mu_B=0$ at the same temperature for both lepton conditions, since at $\mu_B=0$ the leptons contribute equally to both phases; the larger bag pressure of set B raises the boundary by $\simeq5$~MeV. In the neutrino-free case the boundary reaches the cold limit at the chemical potentials of Table~\ref{tab:sets}, so that Sec.~\ref{sec:cold} is recovered as the cold limit. With $\Yl=0.4$ the cold transition moves to lower chemical potentials and densities, by about 53 and 117~MeV in $\mu_B$ for sets A and B, and the shift is larger for set B, whose transition lies at higher density. In terms of density, the hadronic side of the cold transition moves down to $1.72\,n_0$ for set A and to $2.39\,n_0$ for set B.

At low and intermediate temperatures the boundary bends toward larger $\mu_B$ and $n_B$ before turning back toward the chiral line. Along the boundary the Clausius--Clapeyron relation reads $dg/dT=-(s_{\rm QM}-s_{\rm HM})/(n_B^{\rm QM}-n_B^{\rm HM})$, with $s$ the entropy densities. Since the quark phase is denser, the boundary leans toward larger $g$ as long as $s_{\rm QM}<s_{\rm HM}$, which is the case at low temperature, where the 2SC gap suppresses the thermal excitations of the paired quarks. At higher temperatures the light deconfined quarks carry more entropy than the hadrons, $s_{\rm QM}>s_{\rm HM}$, and the boundary turns back. The size of the bulge depends on how close the two pressures are. For set A, and for set B with trapped neutrinos, the boundary moves by at most $\simeq20$--90~MeV in $\mu_B$. For set B without neutrinos, whose cold transition lies in the region where the pressures run almost parallel [Fig.~\ref{fig:scan}(c)], the boundary extends to $\mu_B\simeq1.7$~GeV and comes back abruptly at $T\simeq76$~MeV, where a second crossing of the two pressures appears at much lower $\mu_B$ [Fig.~\ref{fig:phdmu}(d)]; in the density plane [Fig.~\ref{fig:phdn}(d)] the coexistence region extends to $\simeq7\,n_0$, and both boundaries run flat at $T\simeq76$~MeV.

\begin{table}[tbp]
\caption{Temperature jump $\Delta T\equiv T_{\rm QM}-T_{\rm HM}$ (MeV) across the mixed phase of the isentropes, for sets A and B with trapped neutrinos ($\Yl=0.4$) and without neutrinos ($\munu=0$), using the DD2H EOS (DD2N in parentheses).}
\label{tab:dT}
\begin{ruledtabular}
\begin{tabular}{ccccc}
 & \multicolumn{2}{c}{Set A} & \multicolumn{2}{c}{Set B}\\
$\snb$ & $\Yl=0.4$ & $\munu=0$ & $\Yl=0.4$ & $\munu=0$\\
\hline
1 & $+6.1$ ($+6.0$) & $+5.7$ ($+2.2$) & $+6.0$ ($+3.8$) & $+10.2$ ($-0.6$)\\
2 & $+6.8$ ($+4.6$) & $+3.0$ ($-3.4$) & $+7.6$ ($+0.5$) & $+2.0$ ($-7.9$)\\
3 & $+1.6$ ($-2.7$) & $-3.5$ ($-6.2$) & $+1.2$ ($-6.9$) & $-7.0$ ($-10.5$)\\
4 & $-4.2$ ($-7.3$) & $-6.0$ ($-7.4$) & $-5.6$ ($-10.4$) & $-2.2$ ($-10.7$)\\
5 & $-6.6$ ($-8.6$) & $-6.8$ ($-7.8$) & $-7.4$ ($-10.7$) & $-6.5$ ($-10.2$)\\
\end{tabular}
\end{ruledtabular}
\end{table}

\begin{table}[tbp]
\caption{Baryon density of the hadronic end of the mixed phase, $n_B^{\rm HM}/n_0$, and total hyperon fraction of the hadronic phase there, $Y_{\rm hyp}$, along the isentropes, for the DD2H EOS.}
\label{tab:nhm}
\begin{ruledtabular}
\begin{tabular}{ccccccccc}
 & \multicolumn{4}{c}{Set A} & \multicolumn{4}{c}{Set B}\\
 & \multicolumn{2}{c}{$\Yl=0.4$} & \multicolumn{2}{c}{$\munu=0$} & \multicolumn{2}{c}{$\Yl=0.4$} & \multicolumn{2}{c}{$\munu=0$}\\
$\snb$ & $n_B^{\rm HM}$ & $Y_{\rm hyp}$ & $n_B^{\rm HM}$ & $Y_{\rm hyp}$ & $n_B^{\rm HM}$ & $Y_{\rm hyp}$ & $n_B^{\rm HM}$ & $Y_{\rm hyp}$\\
\hline
1 & 1.76 & 0.001 & 1.96 & 0.04 & 2.50 & 0.04 & 5.49 & 0.41\\
2 & 1.91 & 0.03 & 2.48 & 0.16 & 2.86 & 0.12 & 6.29 & 0.46\\
3 & 2.08 & 0.09 & 2.17 & 0.19 & 3.36 & 0.22 & 4.86 & 0.41\\
4 & 1.82 & 0.13 & 1.52 & 0.19 & 2.58 & 0.20 & 2.04 & 0.25\\
5 & 1.34 & 0.14 & 1.05 & 0.19 & 1.68 & 0.18 & 1.30 & 0.23\\
\end{tabular}
\end{ruledtabular}
\end{table}

The densities at which the isentropes enter the coexistence region are listed in Table~\ref{tab:nhm}. For set A, and for set B with trapped neutrinos, the hadronic side of the transition lies below $\simeq3.5\,n_0$ in all cases. For set B without neutrinos, the isentropes with $\snb=1$--3 remain hadronic up to $\simeq5$--$6\,n_0$, close to the central densities of the maximum-mass stars, while those with $\snb=4$ and 5 cross the boundary just above its flat part and deconfine already at about 2 and $1.3\,n_0$. In all cases the transition density first increases with $\snb$ and then decreases, following the shape of the boundary, and at $\snb=5$ deconfinement takes place at lower densities than in cold matter.

\begin{figure*}[tbp]
\includegraphics[width=0.85\textwidth]{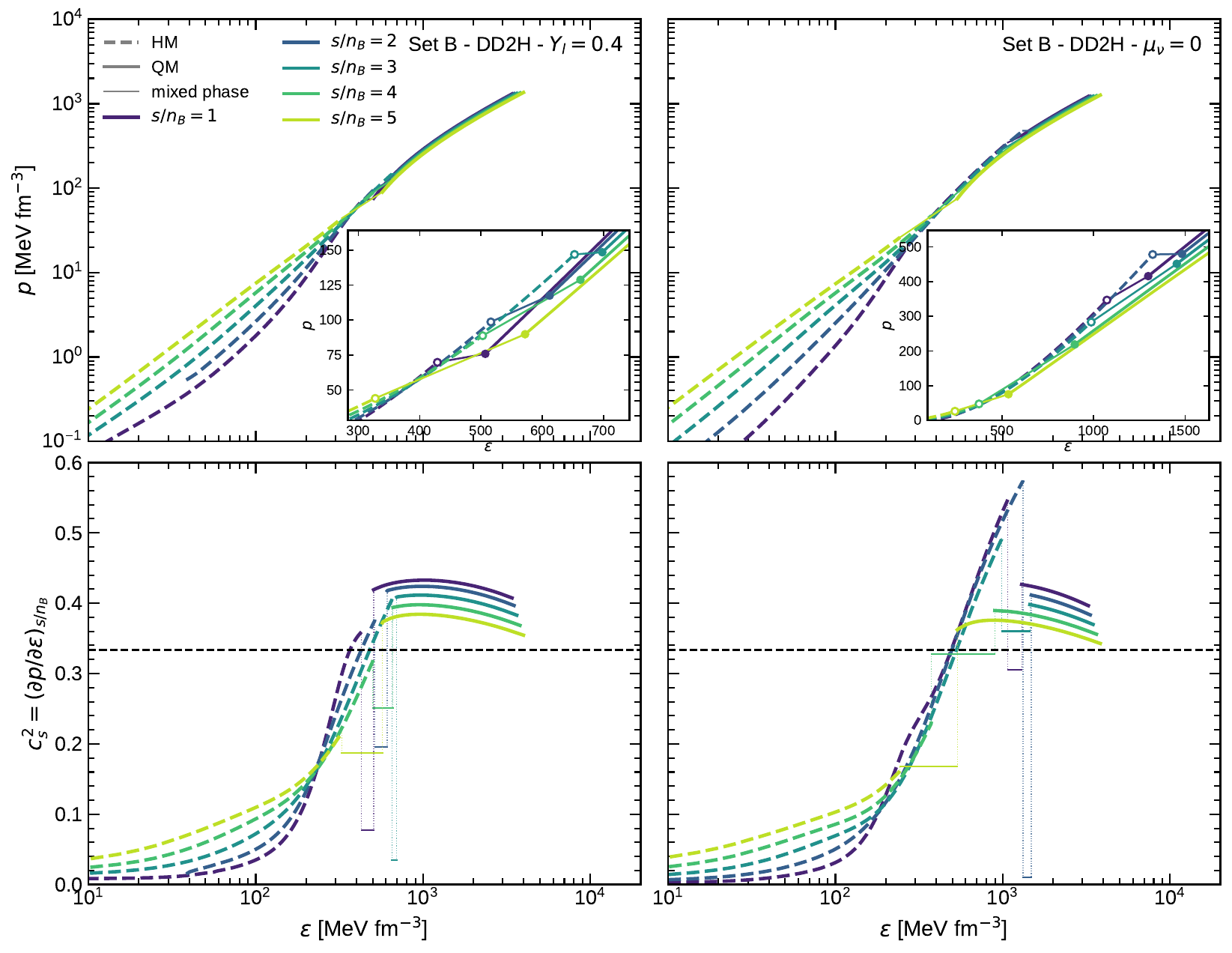}
\caption{Pressure (top row) and squared speed of sound $c_s^2=(\partial p/\partial\varepsilon)_{s/n_B}$ (bottom row) as functions of the energy density for set B with the DD2H EOS, with $\Yl=0.4$ (left) and $\munu=0$ (right), for $\snb=1$--5. Dashed lines: hadronic phase; thick solid lines: quark phase; thin lines: mixed phase. The insets zoom into the mixed phases, whose hadronic and quark ends are marked by open and filled circles; vertical dotted lines join the discontinuities of $c_s^2$. The horizontal dashed line marks the conformal limit.}
\label{fig:eosT}
\end{figure*}

The temperature jumps across the mixed phase are listed in Table~\ref{tab:dT}. For the DD2H EOS, matter heats up as it deconfines at low entropy, by $\simeq6$--10~MeV at $\snb=1$, and cools down at high entropy, by 6--7~MeV at $\snb=5$. The change of sign takes place between $\snb=2$ and 3 without neutrinos and between 3 and 4 with trapped neutrinos. The sign is set by the entropy per baryon of the two phases along their boundaries. At the same temperature, the quark side has a lower $\snb$ than the hadronic side up to $T\simeq50$--60~MeV, depending on the case, and a higher one above. Below that temperature the quark isentrope with the same $\snb$ meets its boundary at a higher temperature, and $\Delta T>0$; above it, $\Delta T<0$. The isentropes with $\snb\lesssim2$ reach the boundary at $T\lesssim50$~MeV and those with $\snb\gtrsim4$ at $T\gtrsim65$~MeV, which explains the change of sign. With the nucleonic EOS the jumps are more negative and change sign at lower entropies: without hyperons the hadronic phase has fewer degrees of freedom and a lower entropy per baryon at a given temperature, so the crossing of the two entropies per baryon moves to lower temperatures, and, with trapped neutrinos, the hadronic end of the mixed phase is hotter. Because of the temperature jump, the two ends of the mixed phase have different pressures. Except for set B without neutrinos, the difference is at most a few tens of \MeVfm, larger at high entropy. For set B without neutrinos, where the boundary is nearly flat in temperature, it is much larger, up to $\simeq$170~\MeVfm, except at $\snb=2$, where $\Delta T\simeq2$~MeV.

Figure~\ref{fig:eosT} shows the EOS and the speed of sound of set B; the results for set A are qualitatively similar, with the transition at lower densities. In the hadronic phase the thermal pressure dominates at low densities, where $p$ and $c_s^2$ grow with $\snb$; at higher densities the curves for different entropies merge. In the quark phase the dependence on $\snb$ is weak: $c_s^2$ decreases slightly with the entropy and remains above the conformal limit in the whole range of the figure. The mixed phase replaces the Maxwell plateau by a segment of finite slope, with $c_s^2=\Delta p/\Delta\varepsilon\simeq0.01$--0.36, small when the two ends have similar pressures. The pressure difference grows with the temperature jump and with the slope of the boundary in the $(T,p)$ plane: for set B without neutrinos at $\snb=4$, where the boundary is nearly flat in temperature, a jump of only 2.2~MeV gives $c_s^2\simeq0.33$, close to the largest value. With trapped neutrinos the transition takes place at low densities, where the hadronic $c_s^2$ is still below the quark one, and the speed of sound jumps upward. Without neutrinos and at $\snb=1$--3, the hadronic phase of set B reaches $c_s^2>0.5$, above the values the quark phase can reach, and $c_s^2$ drops at the transition, as in the cold EOSs with $\mutr\gtrsim1.31$~GeV of Sec.~\ref{sec:cs2}.

\subsection{Particle fractions: hyperons and neutrinos}
\label{sec:frac}

\begin{figure*}[tbp]
\includegraphics[width=\textwidth]{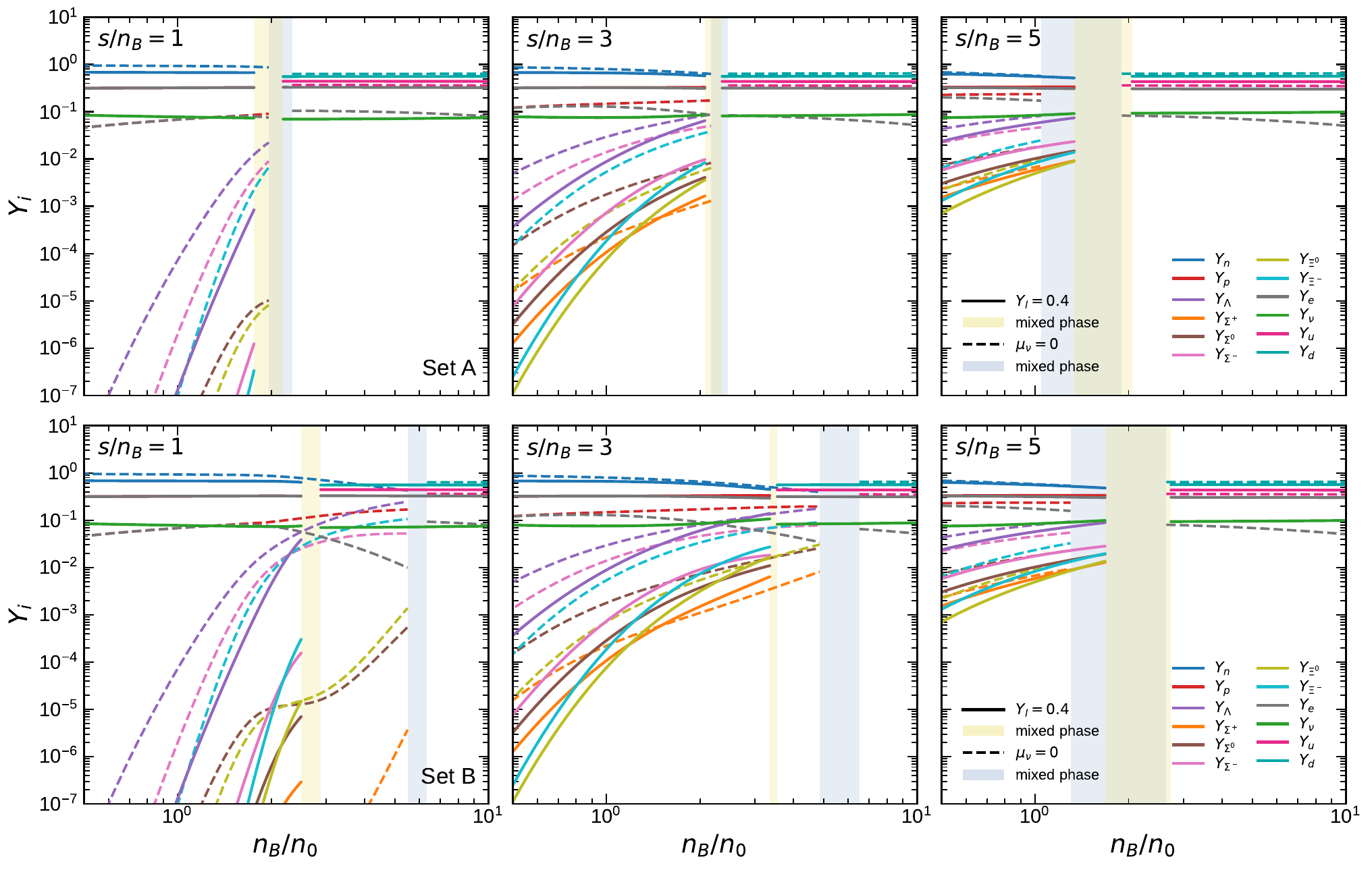}
\caption{Particle fractions as functions of $n_B/n_0$ along the isentropes $\snb=1$, 3 and 5 (columns) for set A (top row) and set B (bottom row), with the DD2H EOS. Solid lines: $\Yl=0.4$; dashed lines: $\munu=0$. The shaded bands are the mixed phases (yellow: $\Yl=0.4$; blue: $\munu=0$). In the quark phase $Y_u$ and $Y_d$ are fractions per quark.}
\label{fig:fracT}
\end{figure*}

The particle fractions along the isentropes are shown in Fig.~\ref{fig:fracT}, and the total hyperon fraction at the transition is given in Table~\ref{tab:nhm}. In cold matter the selection of the sets was made so that set A has no hyperons at the transition and set B has $Y_{\rm hyp}=0.19$ (Table~\ref{tab:sets}). At finite entropy this distinction is largely lost, because neutrinos and temperature act on the hyperons in opposite directions.

Trapped neutrinos suppress the hyperons. With $\Yl=0.4$ the electron fraction of the hadronic phase is $Y_e\simeq0.3$, much larger than in neutrino-free matter, and the matter is more isospin symmetric: there are fewer neutrons to be converted into hyperons, and the charge chemical potential $\mu_e-\munu$, which favors the negatively charged $\Sigma^-$ and $\Xi^-$ through $\mu_b=\mu_B-q_b(\mu_e-\munu)$, is smaller. In addition, the transition takes place at lower densities. As a result, at $\snb=1$ set B, which was designed to deconfine inside the hyperonic regime, has only a few percent of hyperons at the transition, mostly $\Lambda$s, while set A is still essentially hyperon free (Table~\ref{tab:nhm}). Without neutrinos, on the contrary, the hyperons are abundant: at $\snb=1$ set A already contains them at the transition, and in set B, whose transition is pushed to high density, they make up about 40\% of the baryons.

Temperature populates the hyperons thermally. As $\snb$ increases, the hyperon fractions at a given density grow by orders of magnitude (Fig.~\ref{fig:fracT}), and all the species of the octet, including the $\Sigma^+$, $\Sigma^0$ and $\Xi^0$, become present. At $\snb\ge3$ the hyperon fraction at the transition is about 10\% or more for both sets and both lepton conditions, even though at $\snb=5$ the transition occurs at densities below the cold hyperon threshold. The hyperon content of the two sets therefore converges at high entropy:
for $s/n_B\ge4$, $Y_{\rm hyp}$ at the transition lies between 0.13 and 0.25
in all cases. At lower entropies set B retains a larger hyperon fraction.
The difference is largest in neutrino-free matter, where $Y_{\rm hyp}=0.41$
for set B and 0.04 for set A at $s/n_B=1$, whereas with trapped neutrinos
both sets are nearly hyperon free at $s/n_B=1$ and differ by a factor of
2--4 at $s/n_B=2$--3 (Table~\ref{tab:nhm})

Hyperons, in turn, modify the lepton content. Comparing the neutrino fraction of the hadronic phase with (DD2H) and without (DD2N) hyperons at $\Yl=0.4$, we find that without hyperons $Y_\nu$ decreases with density along each isentrope; with hyperons it grows as soon as they appear. The negatively charged hyperons take over the role of the electrons in neutralizing the protons, and at fixed lepton fraction the missing electrons are compensated by neutrinos. In the quark phase the composition is the same for both sets and nearly independent of the density, with $Y_u\simeq0.44$ and $Y_e\simeq0.3$ (to be compared with $Y_u\simeq0.37$ and $Y_e\simeq0.10$ without neutrinos).

\begin{figure*}[tbp]
\includegraphics[width=0.85\textwidth]{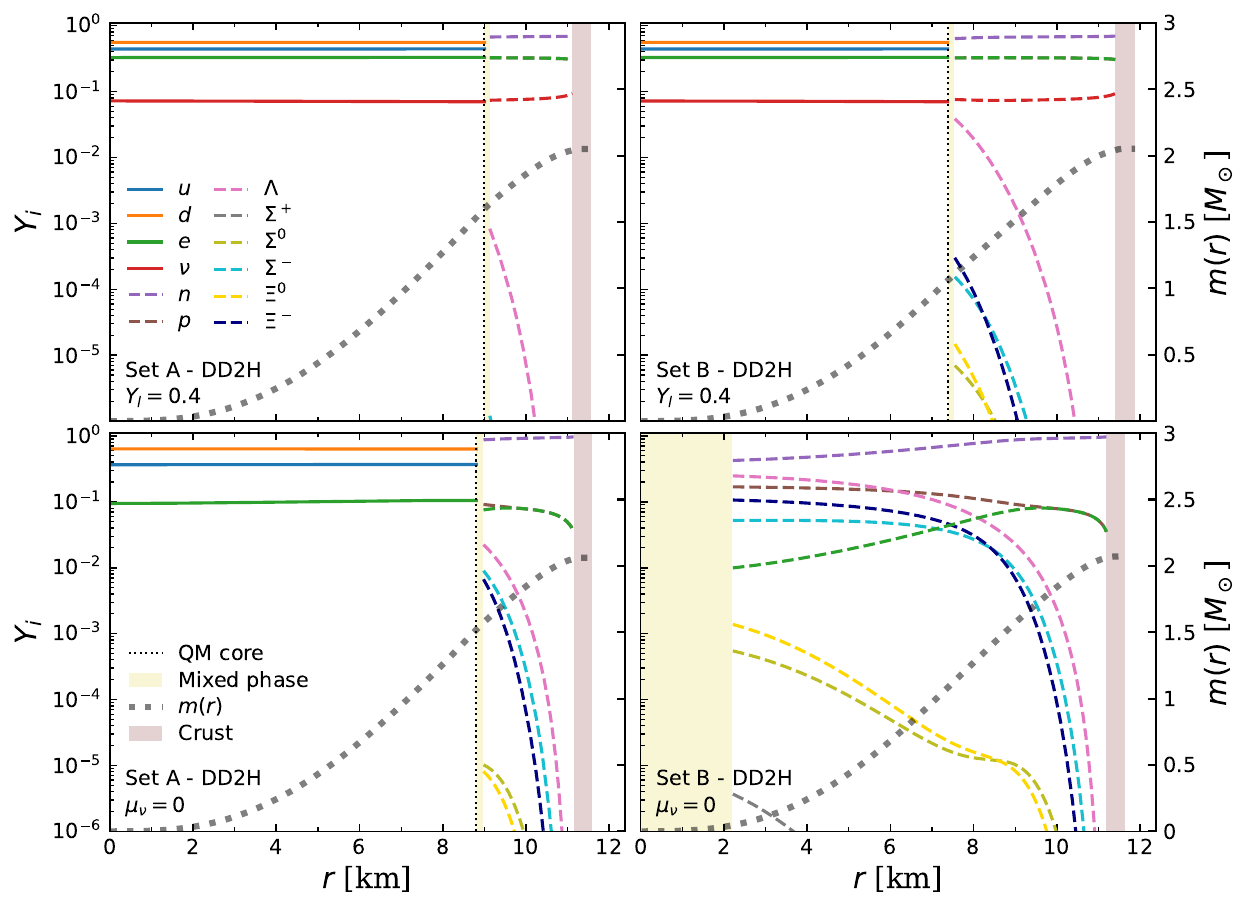}
\caption{Radial profiles of the particle fractions (left axis) and enclosed mass $m(r)$ (thick gray dotted line, right axis) in the maximum-mass star of the hybrid branch at $\snb=1$, for set A (left) and set B (right), with $\Yl=0.4$ (top) and $\munu=0$ (bottom), using the DD2H EOS. The vertical dotted line marks the edge of the quark core, the yellow band the mixed-phase core, and the brown band the crust. The central pressures are $p_c=399$ (set A) and 362~MeV~fm$^{-3}$ (set B) with $\Yl=0.4$, and 388 (set A) and 395~MeV~fm$^{-3}$ (set B) with $\munu=0$.}
\label{fig:profiles}
\end{figure*}

The radial structure of the maximum-mass stars at $\snb=1$ is shown in Fig.~\ref{fig:profiles}. With trapped neutrinos both sets have a large quark core, surrounded by a thin mixed-phase shell and a hadronic mantle. For set A the hadronic mantle is free of hyperons, while for set B they form a thin shell above the core, almost only $\Lambda$s. Without neutrinos the quark core of set A is surrounded by a thin hyperonic shell, with $\Lambda$, $\Xi^-$ and $\Sigma^-$. For set B without neutrinos the maximum-mass star has no pure quark core: its center is in the mixed phase, and hyperons make up about 40\% of the baryons at the inner edge of the hadronic mantle and extend over most of the star. This star lies at the very end of the sequence (Fig.~\ref{fig:mrT}), and its core is dominated by hyperons rather than by quark matter.

\subsection{Mass--radius relations}
\label{sec:mr}

\begin{figure*}[tbp]
\includegraphics[width=0.9\textwidth]{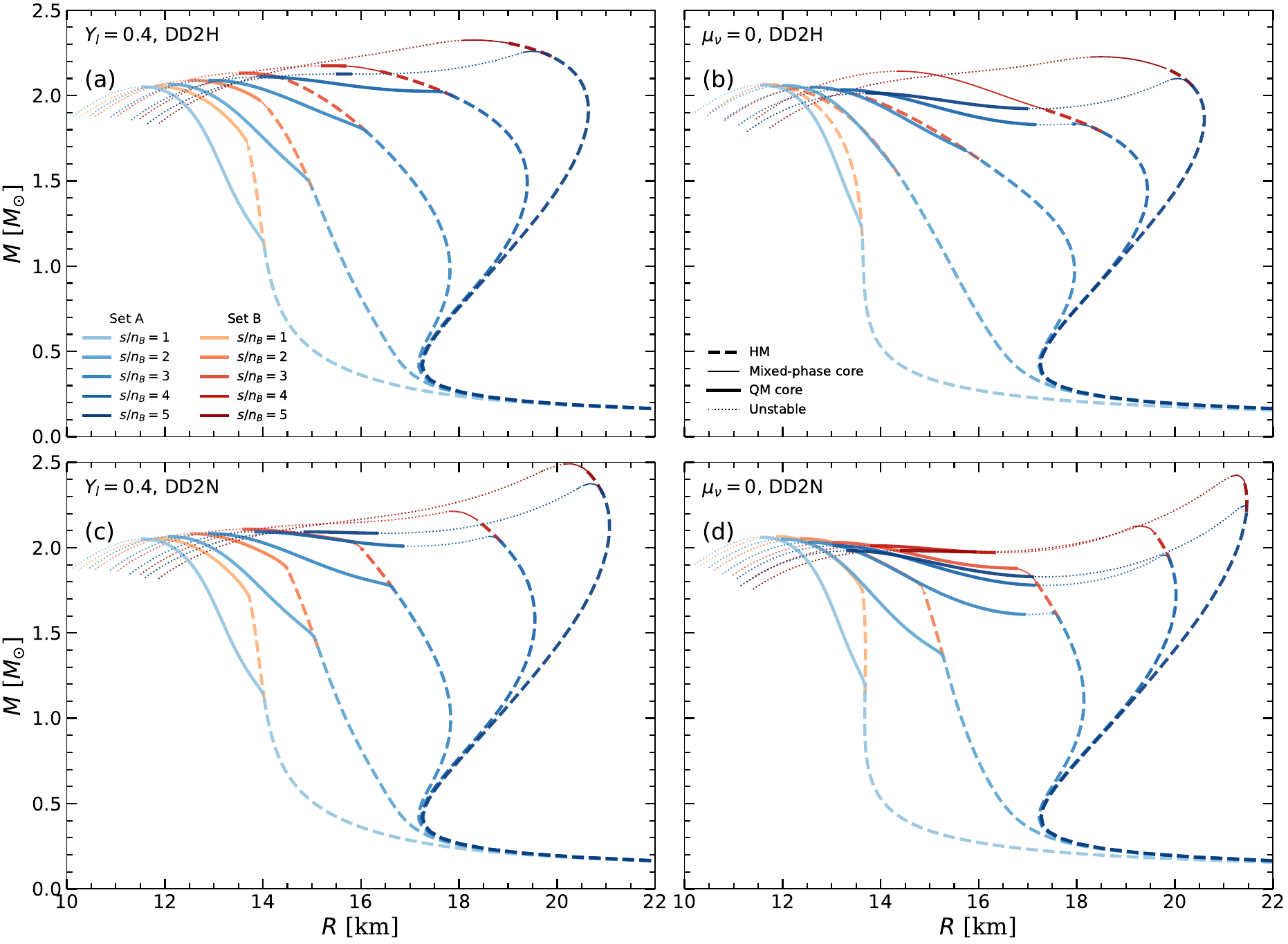}
\caption{Mass--radius relations at constant $\snb=1$--5 for sets A (blue) and B (red), with darker shades for larger $\snb$: (a) DD2H, $\Yl=0.4$; (b) DD2H, $\munu=0$; (c) DD2N, $\Yl=0.4$; (d) DD2N, $\munu=0$. Thick dashed lines: hadronic stars; thin solid lines: stars with a mixed-phase core; thick solid lines: stars with a quark core; dotted lines: unstable configurations.}
\label{fig:mrT}
\end{figure*}

The mass--radius relations are shown in Fig.~\ref{fig:mrT}. The hot hadronic branches exhibit significantly larger radii due to the thermal pressure: at $\snb=5$, the stars close to the onset of deconfinement have radii of about 20~km. These radii are probably underestimated, since the cold crust neglects the thermal pressure of the outer layers (Sec.~\ref{sec:hm}).

The onset mass of deconfinement grows with the entropy. With trapped neutrinos it goes, for both sets, from close to the cold value at $\snb=1$ to $\simeq2.2$--$2.3\,\Msun$ at $\snb=5$. This growth has two origins: at a given central density the hot stars are more massive, and, with trapped neutrinos, the transition density increases with the entropy up to $\snb\simeq3$ (Table~\ref{tab:nhm}). Without neutrinos the onset masses of set A are slightly larger at $\snb\le2$ and smaller at $\snb\ge3$. For set B without neutrinos and $\snb=1$--3, deconfinement only occurs in the central region of stars at the end of the hadronic sequence, and the hybrid branch is either unstable from its onset or extremely short, with a mixed-phase core: the stable stars are essentially hadronic, with about 40\% of hyperons in their cores (Fig.~\ref{fig:profiles}).

The maximum mass of the compact hybrid branch, in contrast, is almost independent of the entropy and of the lepton content: for $\snb\le4$ it lies between 2.03 and $2.18\,\Msun$ in all the cases where the branch exists, close to the cold value $2.06\,\Msun$. The centers of these stars are deep in the quark phase, whose EOS is only weakly sensitive to the temperature and to the neutrinos (Fig.~\ref{fig:eosT}). The central quark matter determines the maximum mass, while the hadronic mantle and the transition determine the onset mass and the radius. Since sets A and B share the quark phase, their maximum masses are very similar whenever both have a quark-core branch.

At the highest entropies the hybrid branch becomes flat or detached from the hadronic one. For set A at $\snb=5$ the stars with a mixed-phase core first reach a local maximum close to the onset, at large radii, and become unstable; a second, compact branch of stars with a quark core then appears. Without neutrinos this second branch is clearly separated, with a minimum at $1.92\,\Msun$ and a maximum at $2.02\,\Msun$, i.e., twin-like configurations of very different radii and nearly the same mass. The first maximum, at $R\simeq20$~km, lies above the second one, so the most massive star of the sequence is the extended one. At $\snb=4$ the hybrid branch without neutrinos shows only a shallow dip, of $\simeq0.005\,\Msun$, close to the onset. With trapped neutrinos the second branch reduces to an inflection point. Thermal twin-like configurations at high entropy were found in Ref.~\cite{r4} with a local vector current and without hyperons or trapped neutrinos; here they persist with hyperons and the nonlocal vector current in neutrino-free matter, while trapped neutrinos flatten the hybrid branch. For set B at $\snb=5$, and at $\snb=4$ without neutrinos, the transition takes place across a mixed phase so wide in pressure that the stars with a mixed-phase core already reach the maximum mass, and there is no stable branch with a quark core.

The nucleonic EOS isolates the role of the hyperons [Figs.~\ref{fig:mrT}(c) and~\ref{fig:mrT}(d)]. With trapped neutrinos and $\snb\le2$ the hyperon content at the transition is moderate, and the DD2N and DD2H sequences are practically identical: onset and maximum masses differ by at most $0.04\,\Msun$. At high entropy the hyperons, populated thermally, soften the hot hadronic EOS, and the hot configurations of DD2N reach larger masses; twin-like configurations appear for set A already at $\snb=4$, both with trapped neutrinos and without them, and without neutrinos a shallow dip is already visible at $\snb=3$. Without neutrinos the differences are larger. In the absence of hyperons, the DD2N EOS is stiffer at high density and the transition of set B takes place at lower chemical potential: at $\snb=1$ the onset is at $1.74\,\Msun$ instead of the end of the hadronic sequence, and a hybrid branch is recovered. At $\snb=4$ and 5 set B also gives twin-like configurations, with a compact quark-core branch that reaches $\simeq2.0\,\Msun$, whereas with DD2H it has no stable quark-core branch at these entropies. At $\snb=5$ some of these compact branches, for set B and for set A with trapped neutrinos, rise less than $0.01\,\Msun$ above their minimum. The hyperons are responsible for pushing the deconfinement of set B in neutrino-free matter to the end of the stellar sequence.

\subsection{Proto-neutron-star evolution at fixed baryonic mass}
\label{sec:pns}

\begin{figure*}[tbp]
\includegraphics[width=\textwidth]{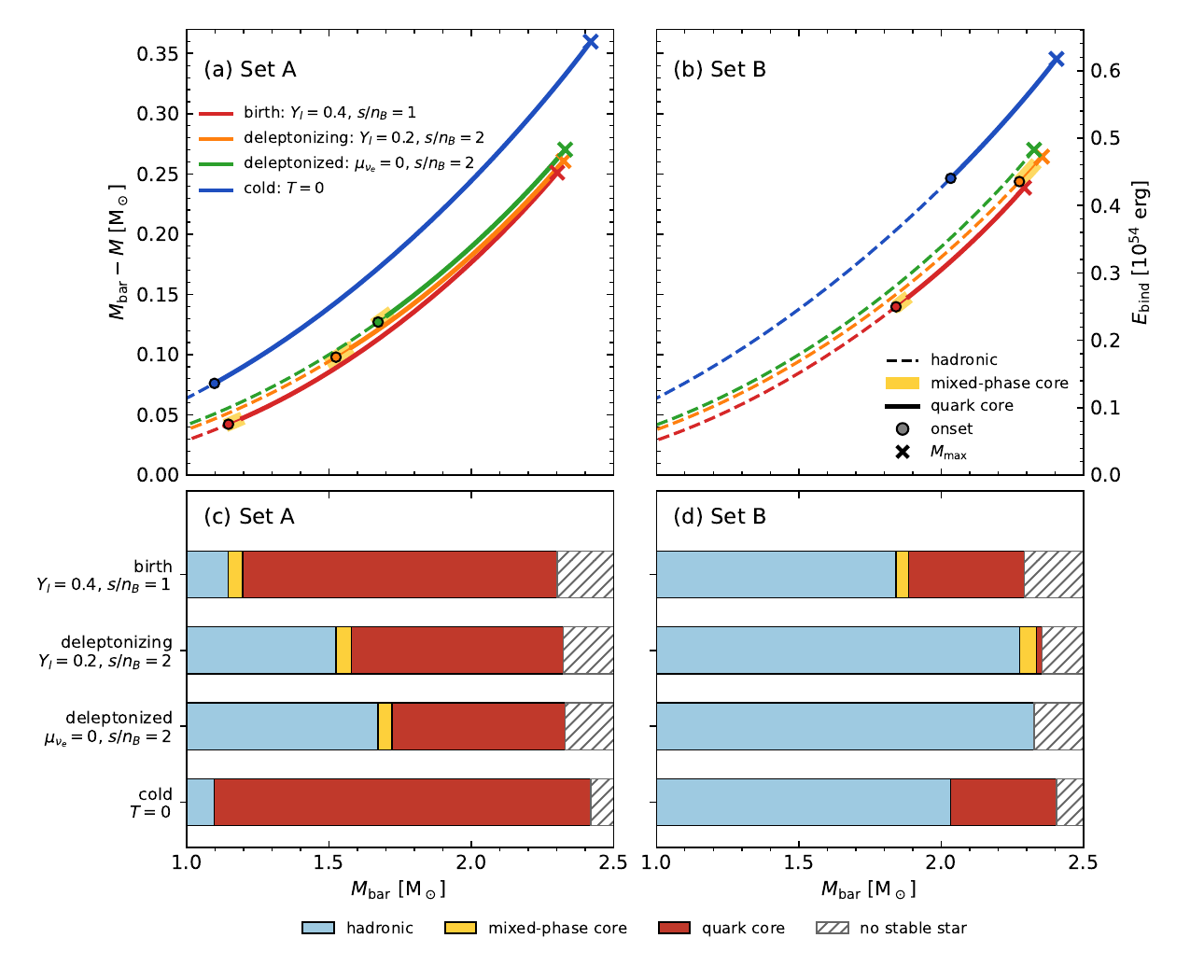}
\caption{Evolution of a proto-neutron star at fixed baryonic mass for set A (left) and set B (right) with the DD2H EOS, at four stages: birth ($\Yl=0.4$, $\snb=1$), deleptonization in progress ($\Yl=0.2$, $\snb=2$), end of deleptonization ($\munu=0$, $\snb=2$) and cold, catalyzed star ($T=0$, $\munu=0$). (a), (b) Binding energy $M_{\rm bar}-M$ as a function of $M_{\rm bar}$ (right axis in $10^{54}$~erg); dashed lines: hadronic stars; thin solid lines on a yellow band: stars with a mixed-phase core; thick solid lines: stars with a quark core; circles: onset of deconfinement; crosses: maximum mass. (c), (d) Composition of the core of stable stars as a function of $M_{\rm bar}$: hadronic (light blue), mixed-phase core (yellow) and quark core (red); hatched: $M_{\rm bar}$ above the maximum of the stable sequence. An isolated star evolves at fixed $M_{\rm bar}$, i.e., vertically upward in (a), (b) and downward in (c), (d).}
\label{fig:pns}
\end{figure*}

The results of the previous subsections refer to fixed thermodynamic conditions. To translate them into an evolutionary picture we follow Refs.~\cite{r8,r13} and consider four snapshots of a proto-neutron star: the lepton-rich stage after birth, with $\snb=1$ and $\Yl=0.4$; an intermediate stage of deleptonization, with $\snb=2$ and $\Yl=0.2$; the end of deleptonization, when the neutrinos have escaped and the core has heated up, with $\snb=2$ and $\munu=0$; and the cold, catalyzed neutron star at $T=0$. Once accretion has ended, the star loses energy through neutrinos but keeps its baryon number, so it evolves at fixed baryonic mass,
\begin{equation}
M_{\rm bar}=m_N\int_0^R\frac{4\pi r^2\,n_B(r)}{\sqrt{1-2Gm(r)/(rc^2)}}\,dr,
\label{eq:mbar}
\end{equation}
with $m_N$ the nucleon mass, rather than at fixed gravitational mass. Since the star radiates energy at fixed $M_{\rm bar}$, its gravitational mass must decrease along the sequence, i.e., the binding energy $M_{\rm bar}-M$ must grow from one snapshot to the next. Figures~\ref{fig:pns}(a) and~\ref{fig:pns}(b) show that this is the case: at fixed $M_{\rm bar}$ the binding energy increases monotonically from birth to the cold star, and the curves of the two sets coincide on their common hadronic branches. This condition also constrains the intermediate stage. With $\Yl=0.2$ and $\snb=1.5$ the star would be more bound than at the end of deleptonization (by $\simeq0.008\,\Msun$ at $M_{\rm bar}=1.5\,\Msun$, for both sets), and an entropy $\snb\simeq2$, close to the maximum reached during deleptonization~\cite{r9}, is needed for the binding energy to lie between those of the neighboring stages. Between birth and the cold star a proto-neutron star with $M_{\rm bar}=1.5\,\Msun$ releases $\simeq$~$0.95\times10^{53}$~erg, about a quarter of it during deleptonization and the rest during cooling, in line with the Kelvin--Helmholtz phase of Refs.~\cite{r9,r13}. These energies are practically the same for both sets, so the deconfinement transition has no appreciable effect on the total energy budget of the cooling star. Figures~\ref{fig:pns}(c) and~\ref{fig:pns}(d) show, for each stage, the ranges of $M_{\rm bar}$ of stars with hadronic, mixed-phase and quark cores.

Before discussing the evolution, we note that the mixed phase of Eq.~(\ref{eq:mix}) is not in mechanical equilibrium: its two ends have different temperatures and pressures, $p_{\rm HM}\neq p_{\rm QM}$ (Sec.~\ref{sec:eos}). The stellar configurations are nevertheless solutions of the TOV equations in hydrostatic equilibrium, since the EOS is continuous and monotonic across the mixed phase. In stars with a quark core, the region where phase equilibrium is violated is a thin shell at the edge of the core, which contains only a few percent of the baryonic mass; it is larger in stars with a mixed-phase core, such as those of set B at $\Yl=0.2$. The evolution, however, does not rely on this construction. A pressure imbalance across the shell would be removed on the sound-crossing time of a fraction of a kilometer, i.e., in microseconds, whereas deleptonization and cooling take seconds to a minute. Heat is transported more slowly, by neutrino diffusion, but over the thin transition region it also equilibrates within milliseconds. A real star should therefore relax at each stage to a configuration with a sharp hadron--quark interface at a single pressure and temperature, i.e., a Maxwell construction at the local temperature, with a jump in $\snb$ across the interface. The pressure of such an interface lies between $p_{\rm HM}$ and $p_{\rm QM}$. We have built sharp-interface configurations explicitly, placing the interface at either $p_{\rm HM}$ or $p_{\rm QM}$, two choices that bracket any intermediate one. In both cases the sequences are stable up to their maximum mass, the onsets of deconfinement and the maximum masses are practically those of Fig.~\ref{fig:pns}, with shifts $\lesssim0.07\,\Msun$, and the maximum baryonic mass is still lowest at birth. The evolutionary picture discussed below does not depend on the treatment of the transition region.

The onset of deconfinement does not follow the lepton content monotonically. In the lepton-rich stage the transition takes place at low density (Sec.~\ref{sec:phd}), and the onset of deconfinement is at its lowest mass among the hot stages. As the neutrinos leave, the onset moves to larger masses; at $\Yl=0.2$ set B has only a mixed-phase core and a very short quark-core branch below its maximum mass. In the deleptonized stage the neutrinos no longer lower the transition density and the hotter hadronic matter supports larger masses, so that the onset moves up further for set A, while set B is purely hadronic up to its maximum mass, as discussed in Sec.~\ref{sec:mr}. In the cold star the onset comes back down (Table~\ref{tab:sets}). 

For set A, stars with $M_{\rm bar}\simeq$~1.15--$1.67\,\Msun$, which include the progenitors of canonical neutron stars, are born with a quark core, lose it when the neutrinos escape and the core converts back into hadronic matter, and recover it when they cool down: the quark core is reentrant. The intermediate stage shows that the core shrinks progressively: the lighter stars have already lost it at $\Yl=0.2$, while heavier stars keep it until the neutrinos have escaped completely. For set B, the quark core formed at birth in stars with $M_{\rm bar}\simeq1.84$--$2.03\,\Msun$ is also erased during deleptonization, already at $\Yl=0.2$, but it is not recovered in the cold star, because the hyperons push the cold transition above the central density of these stars. Only the most massive stars of set B recover a quark core when they cool down.

The maximum baryonic mass of the stable sequence, marked by crosses in Figs.~\ref{fig:pns}(a) and~\ref{fig:pns}(b), is $\simeq2.29\,\Msun$ at birth for both sets and increases at the later stages. Since it is lowest at birth, every star that is stable at birth remains stable (the small decrease between $\Yl=0.2$ and the end of deleptonization for set B only affects stars heavier than the maximum at birth), and none of these evolutions leads to a delayed collapse to a black hole. This is opposite to the behavior of nucleon--quark models, in which deleptonization favors deconfinement and lowers the maximum mass, so that a star born with a baryonic mass above the maximum of the deleptonized sequence collapses~\cite{r8,r10,r13}. The core can thus deconfine, return to hadronic matter and deconfine again while the star remains stable. The latent heat and the change of neutrino opacities associated with these conversions could leave an imprint on the neutrino signal of the Kelvin--Helmholtz phase, which would require a dynamical description of the deleptonization and cooling to quantify.

\section{Conclusions}
\label{sec:concl}

We have studied hot, isentropic hybrid stars with a two-flavor color-superconducting quark core, described by a nonlocal chiral quark model in which the scalar, diquark and vector interactions share the same form factor, and a hyperonic hadronic mantle described by a DDRMF
model with the DD2 parametrization and SU(6) flavor symmetry couplings, extended with the $\phi$ meson, which supports $2\,\Msun$ stars in cold matter.

In cold matter, a scan of the diquark and vector couplings and of a bag pressure shows that the size of the quark core and the maximum mass are controlled by different parameters. The extent of the hybrid branch, and hence the size of the quark core, is determined by the transition chemical potential: transitions below the hyperon onset give large quark branches, and only those not far above it combine a hyperonic hadronic phase with a quark core that is not negligible. The maximum mass, instead, is fixed by the quark couplings, growing with the vector coupling and decreasing with the diquark one, and is practically independent of the bag pressure. Early deconfinement reduces $R_{1.4}$ and $\Lambda_{1.4}$, bringing the latter within the GW170817 interval in most cases, while late deconfinement leaves canonical stars purely hadronic, so that measurements of $R_{1.4}$ and $\Lambda_{1.4}$ constrain the onset mass of the quark core. Because of the nonlocality, the vector repulsion saturates at high density and the speed of sound of the quark phase falls back below the conformal limit, which it then approaches from below as in perturbative QCD, whereas a local vector current drives it toward the causal limit. This happens, however, only far beyond the central densities of stable stars.

We can therefore choose two sets with the same quark phase and the same maximum mass, $2.06\,\Msun$, that differ only in the bag pressure, and hence only in the location of the transition: set A deconfines before the hyperon onset, below $1.4\,\Msun$, and set B after it, in more massive stars and with about 20\% of hyperons in the hadronic phase at the transition. 

At finite entropy per baryon, the hadron--quark boundary bends toward larger chemical potentials at low temperature, where the 2SC gap suppresses the entropy of the quark phase, and turns back toward the chiral line at higher temperature, as dictated by the Clausius--Clapeyron relation. In cold matter and along the isentropes with $\snb\le3$, trapped neutrinos lower the transition density, not only for set B but also for set A, which deconfines before the hyperon onset. This effect originates in the quark sector, and it is opposite to the delay of deconfinement found in nucleon--quark models and in a local NJL model with 2SC pairing~\cite{r8,r10,r14}; at $\snb\ge4$ the ordering of the two lepton conditions is reversed. Without neutrinos, the boundary of set B, whose quark and hadronic pressures run almost parallel, extends to high $\mu_B$, and the isentropes with $\snb\le3$ stay hadronic up to the central densities of the most massive stars. At $\snb=5$, instead, deconfinement occurs below the cold transition density for both sets and both lepton conditions. The isentropes cross the coexistence region through a mixed phase whose two ends have different temperatures: matter heats up as it deconfines at low entropy and cools down at high entropy. For the hyperonic EOS the sign changes between $\snb=2$ and 3 without neutrinos and between 3 and 4 with trapped neutrinos, and without hyperons it changes at lower entropies. The mixed phase replaces the Maxwell plateau by a segment of finite slope.

At finite entropy, and particularly at high entropy or with trapped
neutrinos, the two sets differ much less than in cold matter. Trapped neutrinos make the matter more isospin symmetric, lower the transition density at low entropy and suppress the hyperons, so that set B, designed to deconfine inside the hyperonic regime, has only a few percent of hyperons at the transition at $\snb=1$, almost only $\Lambda$s. Temperature, in turn, populates all the members of the octet, and at $\snb\gtrsim3$ both sets have about 10\% or more hyperons at the transition, whatever the lepton content, even when deconfinement occurs below the cold hyperon threshold. At $s/n_B\ge4$ the hyperon fractions of the two sets at the transition are similar; at lower entropies set B has more hyperons, most markedly in neutrino-free matter. Hyperons also feed back on the leptons: at fixed lepton fraction they replace electrons in neutralizing the protons and raise the neutrino fraction of the hadronic phase. The relative position of the hyperon onset and the deconfinement transition depends on the lepton content and the entropy, not only on the quark-model parameters.

The onset mass of deconfinement grows with the entropy, both because hot stars are more massive at a given central density and because the transition density increases with the entropy up to $\snb\simeq3$. The maximum mass of the compact hybrid branch, by contrast, stays close to the cold value up to $\snb=4$ for both lepton conditions, whenever a stable quark-core branch exists. It is set by the quark matter at the center, whose EOS is only weakly sensitive to temperature and neutrinos, while the hadronic mantle and the position of the transition determine the onset mass and the radius. For set B in neutrino-free matter at $\snb\le3$, deconfinement takes place only at the end of the hadronic sequence, and the stable stars are essentially hadronic, with about 40\% of hyperons in their cores. With the nucleonic EOS a hybrid branch is recovered, which shows that the hyperons are responsible for this delay. At the highest entropies the hybrid branch of set A detaches from the hadronic one, and in neutrino-free matter at $\snb=5$ it gives twin-like configurations, with nearly the same mass and very different radii. These configurations, found previously with a local vector interaction and without hyperons or neutrinos~\cite{r4}, persist with the nonlocal vector interaction and a hyperonic mantle, whereas trapped neutrinos reduce the second branch to an inflection point unless the hadronic phase is purely nucleonic. For set B at the highest entropies, the mixed phase is so wide in pressure that no stable quark-core branch is formed, but with the nucleonic EOS set B also gives twin-like configurations in neutrino-free matter. Thermal twins are thus favored by high entropy and disfavored by both trapped neutrinos and hyperons.

In nucleon--quark models, trapped neutrinos shift deconfinement to higher densities, so that quark matter appears as the neutrinos escape; since this lowers the maximum mass, sufficiently massive proto-neutron stars become metastable and collapse to a black hole during deleptonization~\cite{r8,r10,r13}. In our model the opposite happens: the lepton-rich matter of the newly born star ($\snb\simeq1$, $\Yl=0.4$) deconfines at lower densities than the hot, neutrino-free matter at the end of deleptonization ($\snb\simeq2$, $\munu=0$). Following the star at fixed baryonic mass, the quark core present at birth shrinks as the neutrinos escape and is erased by the end of deleptonization. For set A it reappears when the star cools down, over a range of baryonic masses which contains the progenitors of canonical neutron stars; for set B the hyperons prevent it from reappearing in heavier stars, and only the most massive stars recover a quark core. Since the maximum baryonic mass is lowest at birth and stays above this value at all later stages, no star collapses to a black hole.

Natural extensions are the inclusion of strangeness in the quark sector, a finite-temperature low-density closure consistent with the DD2 parametrization, such as the HS(DD2) table~\cite{r28}, and entropy and lepton-fraction profiles taken from proto-neutron-star simulations, which would follow continuously how the competition between neutrinos and temperature evolves as neutrinos escape, and when the quark core disappears and reappears.

\begin{acknowledgments}
This work has been supported in part by Consejo Nacional de Investigaciones Cient\'{\i}ficas y T\'ecnicas and Agencia Nacional de Promoci\'on Cient\'{\i}fica y Tecnol\'ogica (Argentina), under Grant No.\ PIP2022-GI-11220210100150CO, and by the National University of La Plata (Argentina), Project No.\ X960.
\end{acknowledgments}

\end{document}